\documentclass[twocolumn]{aastex631}

\newcommand{\heii}{\ion{He}{2}}
\newcommand{\oii}{[\ion{O}{2}]}
\newcommand{\oiii}{[\ion{O}{3}]}
\newcommand{\siii}{[\ion{S}{3}]}

\newcommand{\oiv}{[\ion{O}{4}]}

\newcommand{\hb}{H$\beta$}

\newcommand{\hhuma}{Hu$\alpha$}

\newcommand{\izw}{I\,Zw\,18}
\newcommand{\neiiineii}{[\ion{Ne}{3}]/[\ion{Ne}{2}]}
\newcommand{\oiiioii}{[\ion{O}{3}]/[\ion{O}{2}]}
\newcommand{\sivsiii}{[\ion{S}{4}]/[\ion{S}{3}]}
\newcommand{\heiihb}{\ion{He}{2}/H$\beta$}
\newcommand{\nevhua}{[\ion{N}{5}]/Hu$\alpha$}

\newcommand{\nev}{[\ion{Ne}{5}]}
\newcommand{\neii}{[\ion{Ne}{2}]}
\newcommand{\neiii}{[\ion{Ne}{3}]}
\newcommand{\siv}{[\ion{S}{4}]}
\newcommand{\ariii}{[\ion{Ar}{3}]}

\begin{document}

\title{The Interstellar Medium in \izw\ seen with JWST/MIRI: V. Mapping the Ionization Structure and Source(s)}

\correspondingauthor{Ryan J. Vaught}
\email{rrickardsvaught@stsci.edu}
\author[0000-0001-9719-4080]{Ryan J. Vaught}
\affiliation{Space Telescope Science Institute, 3700 San Martin Drive, Baltimore, MD 21218, USA}

\author[0000-0003-2589-762X]{Matilde Mingozzi}
\affiliation{AURA for ESA, Space Telescope Science Institute, 3700 San Martin Drive, Baltimore, MD 21218, USA}

\author[0000-0003-4372-2006]{Bethan James}
\affiliation{European Space Agency Office, Space Telescope Science Institute, 3700 San Martin Drive, Baltimore, MD 21218, USA}

\author[0000-0001-9162-2371]{Leslie~K. Hunt}
\affiliation{INAF -- Osservatorio Astrofisico di Arcetri, Largo E. Fermi 5, 50125 Firenze, Italy}

\author[0000-0002-3703-0719]{Chris Richardson}
\affiliation{Department of Physics \& Astronomy, Elon University, 100 Campus Drive, Elon, NC 27244, USA}

\author[0000-0002-8192-8091]{Angela Adamo}
\affiliation{Department of Astronomy, The Oskar Klein Centre, Stockholm University, AlbaNova, SE-10691 Stockholm, Sweden}

\author[0000-0003-4137-882X]{Alessandra Aloisi}

\affiliation{Space Telescope Science Institute, 3700 San Martin Drive, Baltimore, MD 21218, USA}

\author[0000-0002-0986-4759]{Francesca Annibali}
\affiliation{INAF -- Osservatorio di Astrofisica e Scienza dello Spazio, Via Gobetti 93/3, 40129 Bologna, Italy}

\author[0000-0002-5189-8004]{Daniela Calzetti}
\affiliation{Department of Astronomy, University of Massachusetts Amherst, 710 North Pleasant Street, Amherst, MA 01003, USA}

\author[0000-0002-2954-8622]{Alec S.\ Hirschauer}
\affiliation{Department of Physics \& Engineering Physics, Morgan State University, 1700 East Cold Spring Lane, Baltimore, MD 21251, USA}

\author[0000-0002-0846-936X]{B.~T.~Draine}
\affiliation{Dept.\ of Astrophysical Sciences,
  Princeton University, Princeton, NJ 08544, USA}

\author[0000-0002-4378-8534]{Karin M. Sandstrom}
\affiliation{Department of Astronomy \& Astrophysics, University of California, San Diego, 9500 Gilman Dr., La Jolla, CA 92093, USA}

\author[0000-0002-0986-4759]{Monica Tosi}
\affiliation{INAF -- Osservatorio di Astrofisica e Scienza dello Spazio, Via Gobetti 93/3, 40129 Bologna, Italy}

\author[0000-0003-4857-8699]{Svea Hernandez}
\affiliation{AURA for ESA, Space Telescope Science Institute, 3700 San Martin Drive, Baltimore, MD 21218, USA}

\author[0000-0002-0191-4897]{Macarena G. del Valle-Espinosa}
\affiliation{Space Telescope Science Institute, 3700 San Martin Drive, Baltimore, MD 21218, USA}

\begin{abstract}
Identifying the source of high-ionization emission from [Ne V], \oiv\ and \heii\ in low-metallicity galaxies has long been debated. Recent studies have used the presence of these high-ionization lines to suggest the presence of intermediate-mass black holes ($\sim10^5 M_{\odot}$). Towards unraveling this mystery, we present an analysis of the ionizing sources in the metal-poor galaxy, \izw, performed using observations from JWST Mid-InfraRed Instrument medium-resolution spectrometer (MIRI-MRS) and the Keck Cosmic Web Imager (KCWI). As the nearest (18 Mpc), star-forming, metal-poor galaxy (2\% $Z_{\odot}$), \izw\ is the ideal laboratory for a spatially resolved study of the physical processes producing high-ionization emission at low metallicity. Our observations enable construction of high-spatial resolution (FWHM$\sim$0\farcs7) maps of \oiv, \nev, and other mid-infrared ions, as well as optical \heii\, to trace the ionization structure of the galaxy. We construct maps of \oiiioii, \sivsiii, and \neiiineii, which probe different ionization zones within the galaxy, and identify variation in the \neiiineii\ ratio that spatially aligns with an excess of \neii. Using the optical recombination lines of \hb\ and \heii, we derive the ionizing flux rates of hydrogen, $Q$(H$^{+}$), and doubly-ionized helium, $Q$(He$^{2+}$). We use the ionizing fluxes, and as well as the \nev\ and \heii\ luminosities to explore whether metal-poor stellar populations, shocks, Wolf-Rayet stars, or Intermediate Mass Black Hole best reproduce the observed emission. While we are not able to completely rule out low-metallicity Wolf-Rayet stars, we find that a significant contribution from an unseen IMBH is needed to reproduced the observed emission.
\end{abstract}

\section{Introduction} \label{sec:intro}
The primary drivers of nebular emission arising from high-ionization species in dwarf, starburst, low-metallicity galaxies are a longstanding mystery \citep{Garnett1991ApJ...373..458G,Izotov1998ApJ...497..227I,izotov2012, Cervino2002,thuan05,Kehrig2011A&A...526A.128K,Shirazi2012MNRAS.421.1043S,Kehrig2015ApJ...801L..28K,Kehrig2018,Schaerer2019A&A...622L..10S,Senchyna2020MNRAS.494..941S}. Blue compact dwarf (BCDs) are nearby dwarf galaxies characterized by their blue colors, low-metallicities, and high specific star-formation rates (sSFR; star formation per stellar mass) given their small sizes \citep{gildepaz03}. Many BCDs exhibit nebular He~II~$\lambda4686$ \AA\ arising from the recombination of doubly-ionized helium, and in some cases, collisionally excited \nev$\lambda3426$ \AA\ emission \citep[e.g.,][]{thuan05,izotov2012,Shirazi2012MNRAS.421.1043S,izotov21}. With JWST, \oiv$\lambda25.9\micron$ and \nev$\lambda14.32\micron$ emission has been detected in BCDs \citep{Hunt2025_MIRI1, Mingozzi2025, delValleEspinosa2026, Daoutis2026}. The production of this high-ionization emission requires sources capable of generating significant ionizing flux above $> 54$ eV and $> 97$ eV. 

For He$^{+}$ and O$^{3+}$, massive stars ($>30 M_{\odot}$) or those very peculiar evolutionary phases \citep[e.g., Wolf-Rayet, stripped stars, and X-ray binaries;][]{Crowther2007ARA&A..45..177C,Gotberg2019,Garofali2024} with high effective temperatures \citep[$T_\mathrm{eff}\sim 10^5$ K,][]{Tumlinson2000}, produce a sizable quantity of ionizing flux $> 54$ eV. In the case of Ne$^{4+}$, this feature has been typically considered a signature of black holes accreting gas from their surroundings at the centers of galaxies \citep[active galactic nuclei, AGN;][]{thuan05,Mignoli2013,Rodriguez-Ardila2025FrASS..1248632R}. However, at low metallicity, it is difficult to distinguish the source of high-ionization emission from either a hard stellar radiation field or AGN activity  \citep[e.g.,][]{Leitherer1999, Eldrige2017, Telford2023}, and within extremely low-metallicity BCDs, it has proven difficult to directly connect their high-ionization emission to its source \citep{Pakull1986Natur.322..511P, Garnett1991ApJ...373..458G, Guseva2000ApJ...531..776G, Kehrig2013,Kehrig2018,Schaerer2019A&A...622L..10S, RickardsVaught2021}.

One potential source of high-ionization emission is Wolf-Rayet (WR) stars. WRs are massive, core helium-burning, stars undergoing mass-loss and powering radiation-driven winds. High-ionization emission can be tied to WR stars where the narrow (or nebular) ISM emission is accompanied by broad He II emission generated by their mass-loss and stellar winds \citep{Crowther2007ARA&A..45..177C}. However, observations and modeling of WR stellar-winds have demonstrated that the strength of the wind is metallicity dependent, substantially weakening with decreasing metallicity \citep[][]{Crowther2006A&A...449..711C,Senchyna2017MNRAS.472.2608S,Krticka2025}. Since WR stars are often confirmed through their broad, wind generated, emission features, confirming their presence in BCDs is extremely difficult \citep{Shirazi2012MNRAS.421.1043S}.  

Another alternative are very massive stars \citep[$>100 M_{\odot}$;][]{Vink2015}. Due to the short lifetimes \citep[2-3 Myr;][]{Yusof2013}, very massive stars (VMSs) f present, are expected to be found only in very young star clusters, potentially in larger numbers within clusters that contain low-metallicity gas \citep{Chon2024}. As a consequence of the mass-luminosity relationship, VMSs are significantly more luminous than massive stars, producing large amounts of ionizing flux beyond 54 eV \citep[][]{Yusof2013,Crowther2016}. However, like WR stars, their winds decrease with decreasing metallicity. While this also increases their ionizing flux \citep{Martins2025,Hawcroft2025}, it also makes them more difficult to detect. A recent analysis by \citep{Gonzalez-Tora2025} shows that the strength of broad wind features originating from weak-winds can be lost when integrating over large apertures, pressing the need for higher-spatial resolution observations of high-ionization emission regions. 

 Ultra-luminous X-Ray sources \citep[ULXs,][]{Pakull2002, pakull_grise_motch_2005} are also considered as sources of the high-ionization emission in BCDs. The high X-ray luminosities of ULXs, originally thought to originate from intermediate mass black holes \citep{Colbert1999}, derive from super-Eddington mass transfer between stellar mass objects \citep{King2020,Garofali2024}. ULXs populate the high-end tail of the X-ray binary luminosity distribution, which makes them favored to explain high-ionization emission in low-metallicity galaxies because this portion of the distribution becomes enhanced at low-metallicity \citep{Lehmer2021}. 

Finally, it has also been suggested that shocks can produce high-ionization emission. Shocks can be generated through interaction between the interstellar medium and the energy input originating from supernova explosions of the most massive stars \citep{Allen2008ApJS..178...20A, MAPPINGS_V_2017}. In certain conditions, shocks can sufficiently ionize gas in a way that the emergent nebular line emission is similar to those of H II regions \citep{flury2024}. In ideal gas condition and fast enough shock velocities, shocks can generate the ionizing flux needed to produce \nev \citep{thuan05,Alarie2019R, flury2024}. 

Adding to the list of potential high ionization sources, recent JWST MIRI medium-resolution spectrometer (MRS) observations performed by \cite{Mingozzi2025}, \cite{delValleEspinosa2026}, and \citep{Daoutis2026}, of \nev\ and \oiv\ emission in low-metallicity BCDs now point towards IMBHs as the most likely drivers of high-excitation emission in these galaxies.  Of BCDs, \izw\ is the ideal laboratory. \izw\ is located at a distance of 18.2 $\pm$ 1.5 Mpc \citep{Aloisi2007}, allowing for a high-spatial resolution analysis of it's ionization structure. The galaxy is extremely metal poor \citep[12+log(O/H) $\sim$ 7.2;][]{Zwicky1966,Searle1972ApJ...173...25S,Skillman1993,Izotov1999ApJ...511..639I,Kehrig2016,Mingozzi2022, RickardsVaught2025} reminiscent of the star-formation conditions present in the early-Universe, and has a stellar mass  \citep[$\sim 10^6 - 10^7 M_{\odot}$][]{Annibali2013,Fumagalli2010,Madden2014,Nanni2020, Bortolini2024} optimal for hosting an IMBH. Decades of work have already been performed in trying to explain \izw's \heii\ emission \citep{Dufour1996ASPC...98..358D,thuan05,Lebouteiller2017A&A...602A..45L,Kehrig2018, RickardsVaught2021,Kehrig_2021,oskinova22,Hunt2025_MIRI1}, and the discovery of \nev\ emission in the galaxy \citep{Hunt2025_MIRI1} only adds further mystery to the case.

In order to shed light on \izw\ ionizing sources, in this work we perform a detailed spatially resolved analysis of its ionization structure using JWST MIRI/MRS data. This work is the fifth installment in a series of papers analyzing JWST MIRI/MRS observations of \izw. The first two papers reported results from spectra extracted from eleven apertures across the galaxy \citet{Hunt2025_MIRI1,Hunt2025_MIRI2}. The third paper in the series analyzed the oxygen abundance including \oiv\ \citep{RickardsVaught2025}, and the fourth paper will present the emission-line maps, kinematics, and an analysis of feedback (Hunt et al., submitted).

\section{Data} 
\label{sec:obs_data}

In our analysis of the source of ionization in \izw, we rely on data from two wavelength regimes: the mid-IR probed by JWST/MIRI-MRS, and  optical emission from Keck-KCWI observations \citep{RickardsVaught2021}. 

\subsection{JWST MIRI-MRS}
MIRI/MRS observations of I Zw 18 were obtained from Cycle 2 JWST program PID 3533 (PIs: Aloisi \& Hunt). As shown by the red box in Figure \ref{fig:FoV}, two pointings were needed to cover the two star-forming complexes of the galaxy. A 4-pt dither was performed for each pointing. Because the galaxy completely fills the instrumental field of view, a dedicated background image was obtained for background subtraction. The MIRI/MRS instrument was configured to cover the mid-IR spectrum between 5$\mu$m and 28$\mu$m  which was achieved using the four channels and three grating settings (SHORT, MEDIUM, and LONG). The final data cube has been constructed to have has a pixel scale of 0\farcs13$\times$0\farcs13 across the full mid-IR wavelength range. For a detailed description of the data reduction regarding the MIRI/MRS reduction see \cite{Hunt2025_MIRI1}. The red box in Figure \ref{fig:FoV} shows the Ch. 4 field of view covered by the MIRI/MRS observations. 

The spectral resolving power and angular resolution of MIRI/MRS is wavelength dependent. The former is well approximated by Equation 1 from \cite{Jones:2023_resolving_power} and ranges between $R\sim4000-1000$ between 5$\mu$m and 28$\mu$m. The angular resolution for each wavelength slice can be approximated using Equation 1 from \cite{Law2023}; for the reddest mid-IR line of interest we examine here, \oiv, the MIRI angular FWHM is 0\farcs96. 

\subsection{Keck KCWI}
\begin{figure}
    \centering
    \includegraphics[width=\linewidth]{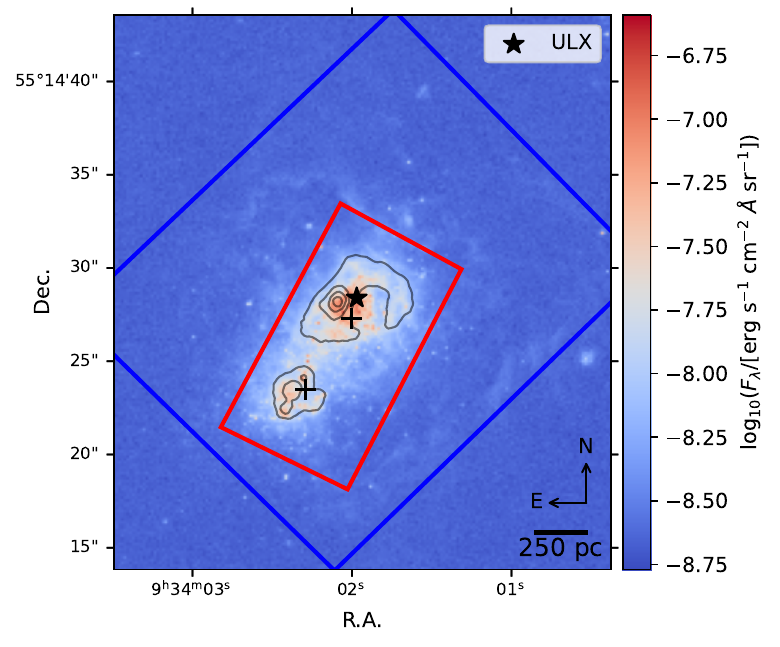}
    \caption{The Keck-KCWI and JWST-MIRI/MRS coverage of \izw. We overlay the Keck-KCWI (blue-solid) JWST-MIRI/MRS Ch.4 (red-solid) instrument fields of view on top F606W Hubble Space Telescope imaging of \izw\ \citep{Aloisi2007}. We also show the position of \izw's Ultraluminous X-ray source \citep[ULX, ][]{Thuan2004ApJ...606..213T}. To help identify the emission co-spatial with the SE and NW star forming complexes, we overlay contours of H$\beta$ emission for 5 levels between 0.4-2.4 $\times 10^{-16}$ erg s$^{-1}$ cm$^{-2}$ and the center of the SE and NW apertures \citep[see Table 1 in][]{Hunt2025_MIRI1} (black-crosses) covering the star-forming complexes.}
    \label{fig:FoV}
\end{figure}

Observations of \izw's stellar and nebular emission within the wavelength range, $3700$\,\AA\ - $5500$\,\AA, were obtained from KCWI imaging \citep{RickardsVaught2021}. The data consist of 4 pointings that were observed in clear conditions. KCWI was configured with small slicer and large blue (BL) grating enabling a spectral resolution of R$\sim$3600 (or 80 km s$^{-1}$), and pixel scale of 0\farcs15$\times$0\farcs35. The KCWI observations were reduced using the Version 1.0.1 Python implementation of the KCWI Data Extraction and Reduction Pipeline (KDRP)\footnote{\href{https://github.com/Keck-DataReductionPipelines/KCWI\_DRP}{KCWI DRP-Python}}. Prior to mosaicking the pointings into a single image, the images of each pointing are re-projected onto a uniform 0\farcs15$\times$0\farcs15, or 13pc$\times$13pc, pixel grid. From standard star observations, the KCWI angular FWHM is 0.7\arcsec\ \citep{RickardsVaught2021}. The images are average combined, resulting in a single spectral datacube of \izw. The H$\beta$ map shown in Figure \ref{fig:FoV} convey the field of view covered by the KCWI mosaic. \cite{RickardsVaught2021,RickardsVaught2024} provide additional details of the KCWI observations and mosaicking.

\section{Construction of emission-line maps \label{sec:maps}}

In order to examine the line ratios of the ionized gas and compare them with models, we have created the emission-line maps from the optical to the mid-IR. The details regarding continuum subtraction and emission-line fitting were first described in \cite{RickardsVaught2025}, for convenience we summarize the details in the following sections.

\subsection{Stellar Continuum Subtraction}
Unlike the mid-IR, where the continuum emission is predominantly set by dust emission, the optical continuum and Balmer absorption is dependent on the underlying stellar population. To remove the stellar continuum and absorption underlying the Balmer emission, we fit the KCWI continuum, on a pixel-by-pixel basis, using {\tt LZIFU} \citep{Ho2016}. {\tt LZIFU} is an implementation of the penalized pixel fitting routine \citep[{\tt pPFX},][]{Cappellari2004} optimized for use on spectral data cubes. We fit the stellar component with SSPGeneva\footnote{For a complete description see, \href{https://home.iaa.csic.es/~rosa/research/synthesis/HRES/ESPS-HRES.html}{SSPGeneva}.} stellar templates with sub-solar metallicities down to 10\% solar \citep{GonzalezDelgado2005SSPGeneva, Martins2005}. After fitting the stellar continuum, we subtract the modeled stellar continuum from the spectrum, resulting in a pure emission line datacube. Generally, the stellar absorption component underlying the Balmer transition in \izw\ is small with respect to the nebular emission. 

The emission lines in the mid-IR are unaffected by any underlying stellar absorption, but ionic transitions located between 7.5\micron\ and 12.5\micron\ overlap with a strong, broad, silicate absorption feature at 9.7\micron. This absorption feature indicates the presence of dust, and has been identified as well as fitted via SED modeling, in the MIRI/MRS spectroscopy of low-metallicity systems such as SBS-0335-052E and CGCG 007-025 \citep{Mingozzi2025, delValleEspinosa2026}. In the case of \izw\ no silicate feature is detected in the MIRI/MRS data \citep{Hunt2025_MIRI2}; thus we refrain from modeling the dust continuum in the MIRI mid-IR data.

\subsection{Convolved Cubes}
The MIRI/MRS and Keck-KCWI data differ in their native spatial resolutions. The MIRI/MRS spatial FWHM is wavelength dependent varying between 0\farcs3 and 1\farcs0 at 5\micron \, and 27\micron\ \citep{Law2023}, while the KCWI spatial FWHM is nominally 0\farcs7 across between 3700\AA\ and 5500\AA \citep{RickardsVaught2021}. Of the emission lines to be used in emission line ratios, \oiv\ at 25.89\micron\ has the coarsest spatial resolution. Thus to aid in comparisons involving the [O IV] line, we degrade the continuum-subtracted KCWI datacube and MIRI/MRS datacubes to the spatial resolution at 26\micron. We convolve the data assuming a Gaussian PSF for both the MIRI/MRS and KCWI. Specifically for MIRI/MRS, we assumed a Gaussian PSF at each wavelength estimated using the equation presented in \cite{Law2023}. The Gaussian width of the convolution kernel was calculated using the the quadrature difference, $\sigma_k=\sqrt{\sigma^2_{\rm{target}}-\sigma^2_{\lambda}}$ between the target and MIRI/MRS PSF, $\sigma^2_{\lambda}$, at a given wavelength. To conserve the highest spatial resolution comparison between the two  wavelength regimes, we also construct an additional MIRI/MRS datacube that is convolved to the spatial FWHM at 18\micron, where the MIRI/MRS PSF matches that of KCWI.

\subsection{Emission Line Fitting}
\label{sec:emission-line_fitting}
We fit the emission lines in both the MIRI/MRS and KCWI datacubes with a single Gaussian model plus a linear continuum,
\begin{equation}
    G(\lambda)=A\times e^{-\frac{(\lambda-\lambda_{0})^2}{2\mu^2}}+m\times(\lambda-\lambda_{0})+b,
\end{equation}
where $\mu$ is the linewidth, A, is the amplitude, $\lambda_{0}$, the wavelength of the transition, $m$, the slope of the continuum, and $b$ is the additive offset. Inspection of the fits revealed no need for an additional Gaussian component. The uncertainty in the continuum subtraction, for the KCWI spectra will dominate the uncertainty in the measured, and in particular weak, emission-line fluxes. To determine the flux uncertainties we followed a Monte-Carlo scheme described in \citep{RickardsVaught2024}. \cite{Hunt2025_MIRI1}, \cite{RickardsVaught2025}, and Hunt et al. (submitted.) investigated the internal extinction across the galaxy using mid-IR as well as optical HI recombination lines and found the extinction intrinsic to the galaxy is consistent with $A_V\sim0$. Based on this analysis we do not correct the emission line fluxes for reddening.

\section{Comparison Models\label{sec:model_descriptions}}

In this work we make use of spatially resolved maps of mid-IR and optical emission to investigate the source(s) ionizing the gas in \izw. We aim to compare observed emission-line ratios, and ionizing flux, to those predicted by photoionization models of stars, shocks, ULXs and IMBHs. 
In the following subsections, we describe the specific set of models that will be used in our analysis.

\subsection{Spectral Synthesis Models}
\label{sec:model_descriptions_sb99}
To compare our observations to the ionizing output of theoretical stellar populations, we make use of the updated STARBURST99 (SB99) spectral synthesis models \citep{Leitherer1999,Hawcroft2025}. Described in detail in \cite{Hawcroft2025}, the models have been updated using the latest generation of GENEC\footnote{\url{https://www.unige.ch/sciences/astro/evolution/en/database}} stellar evolutionary tracks for a wide range of metallicity conditions, rotation, and VMS which are expected to be commonly formed in low metallicity environments. The models assume a single-star (i.e., no binaries) stellar population with total mass 10$^6M_{\odot}$, Kroupa IMF, ages between 1 Myr to 25 Myr, for metallicities 1.4$Z_{\odot}$, 1.0$Z_{\odot}$, 0.43$Z_{\odot}$, 0.14$Z_{\odot}$, 0.03$Z_{\odot}$ as well as zero-metallicity (i.e, pristine). Below the metallicity of \izw\ the model populations contain no WR stars as they are not predicted by the stellar evolutionary tracks \citep{Groh2019A&A...627A..24G}

\subsection{Shocks}
\label{sec:model_descriptions_shocks}
Shocks are another source of ionizing flux capable of producing low- to high-ionization emission lines \citep{MAPPINGS_V_2017}. We use the \cite{flury2024} set of shock models to examine the emission-line signatures of radiative shocks. The models are constructed within the MAPPINGS V framework \citep{MAPPINGS_V_2017}, and include the implementation of uniform empirical abundance patterns \citep{Nicholls2017} and atomic data from CHIANTI \citep{DelZanna2021_CHIANTI}. The models include grids for radiative shocks plus a bremsstrahlung precursor shock with velocities, $v_s=$50$-$1000 km s$^{-1}$, and magnetic field strengths, $B=[10^{-4},0.1, 1.0, 10]~ \mu$G. 

\begin{figure*}
    \centering
    \includegraphics[width=0.32\linewidth]{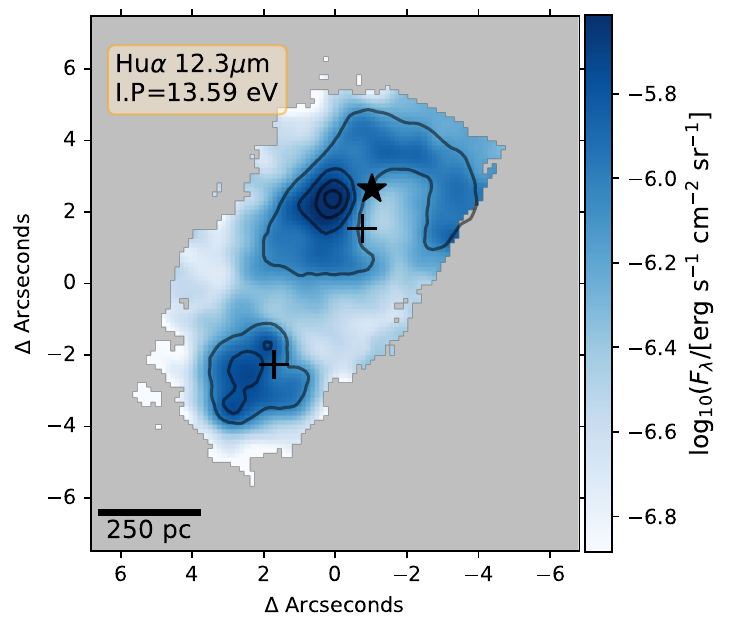}
    \includegraphics[width=0.32\linewidth]{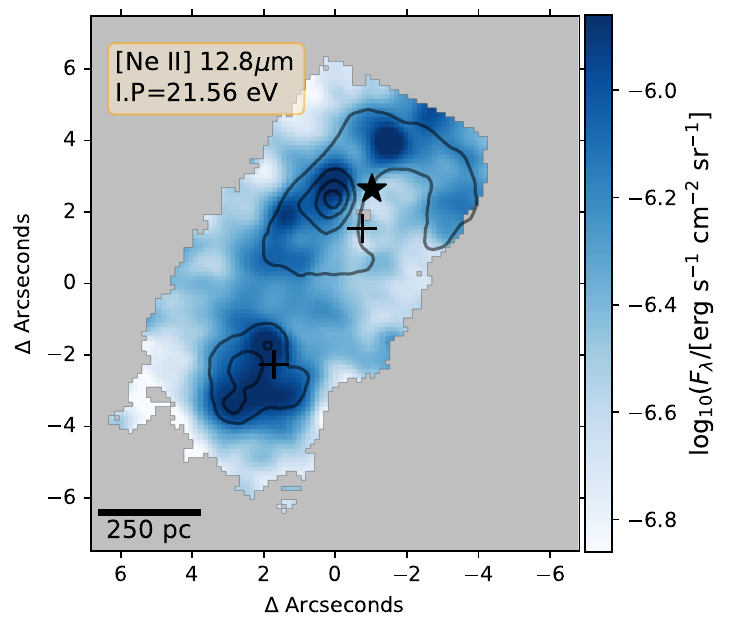}
    \includegraphics[width=0.325\linewidth]{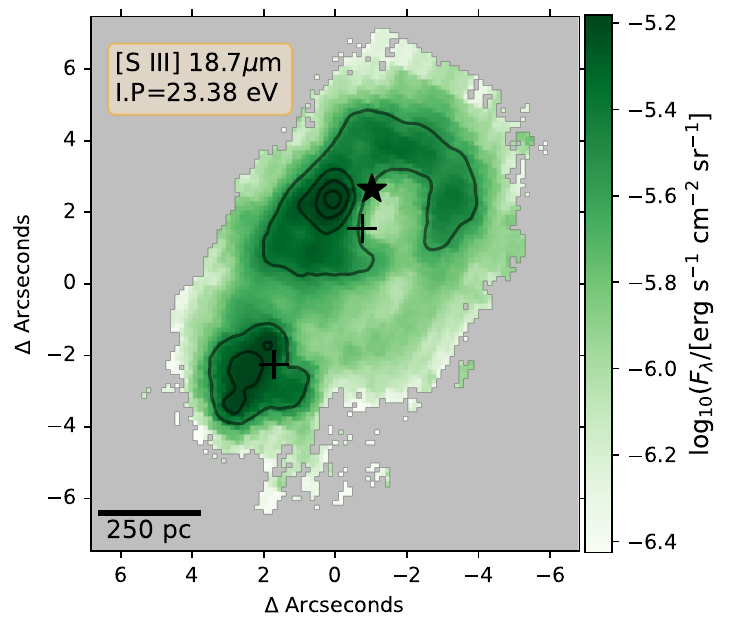}
    \includegraphics[width=0.32\linewidth]{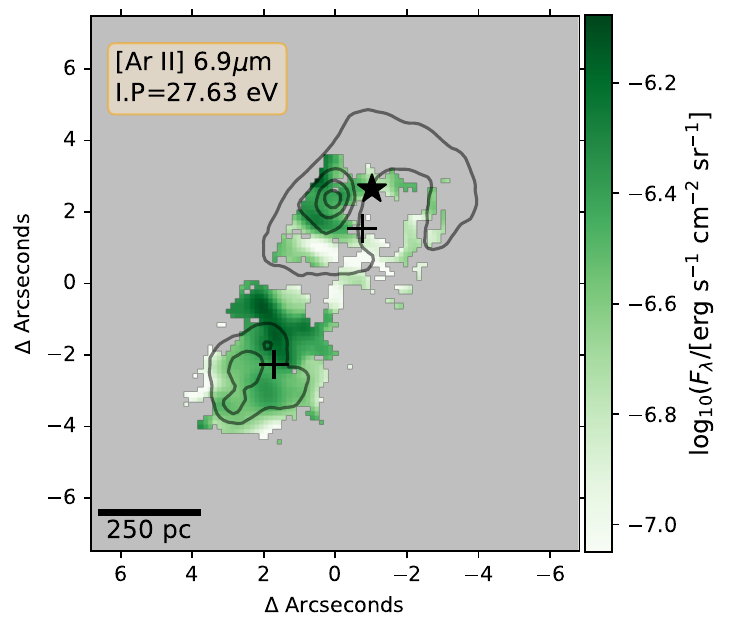}
    \includegraphics[width=0.33\linewidth]{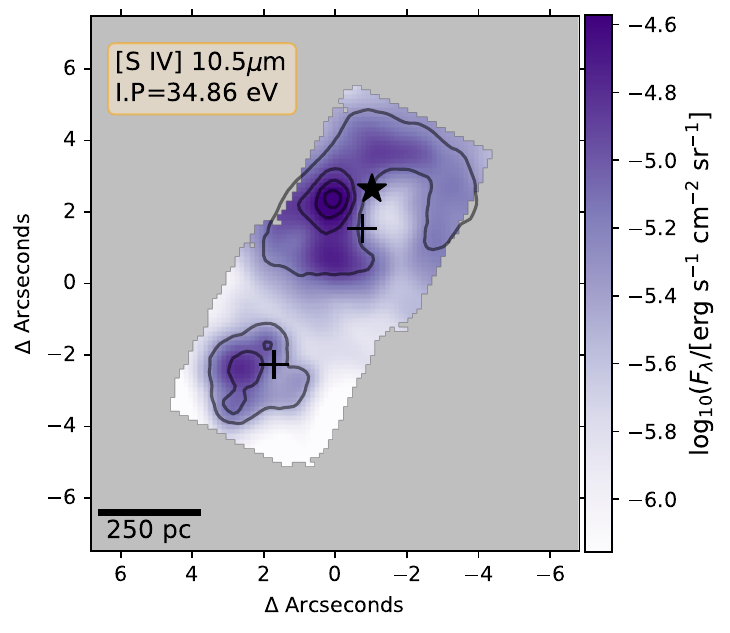}
    \includegraphics[width=0.325\linewidth]{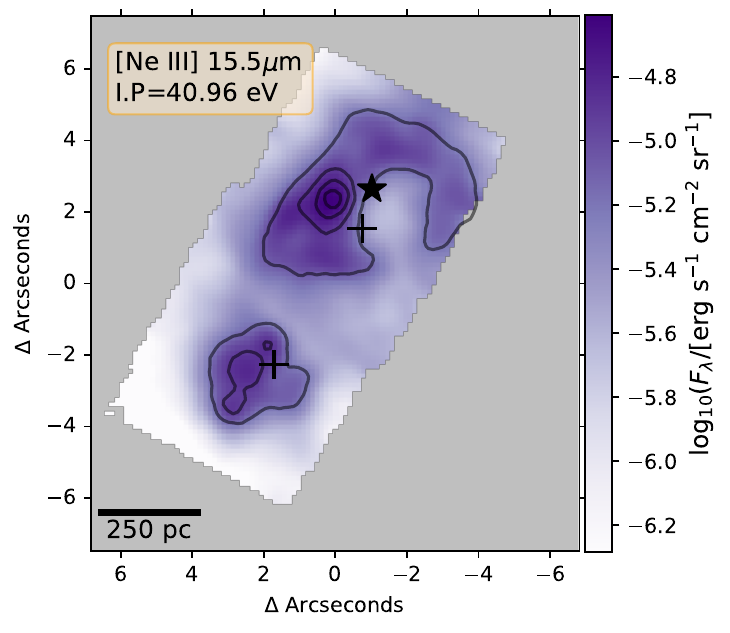} 
    \includegraphics[width=0.32\linewidth]{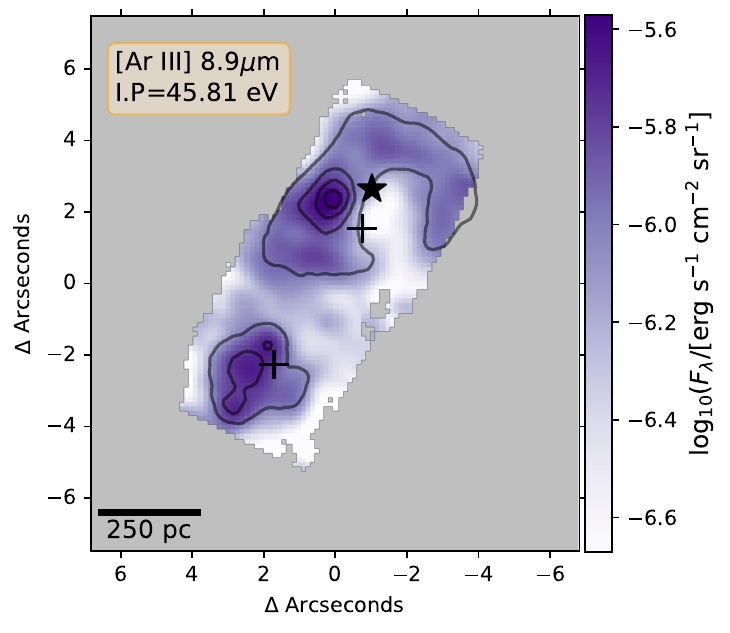}
    \includegraphics[width=0.33\linewidth]{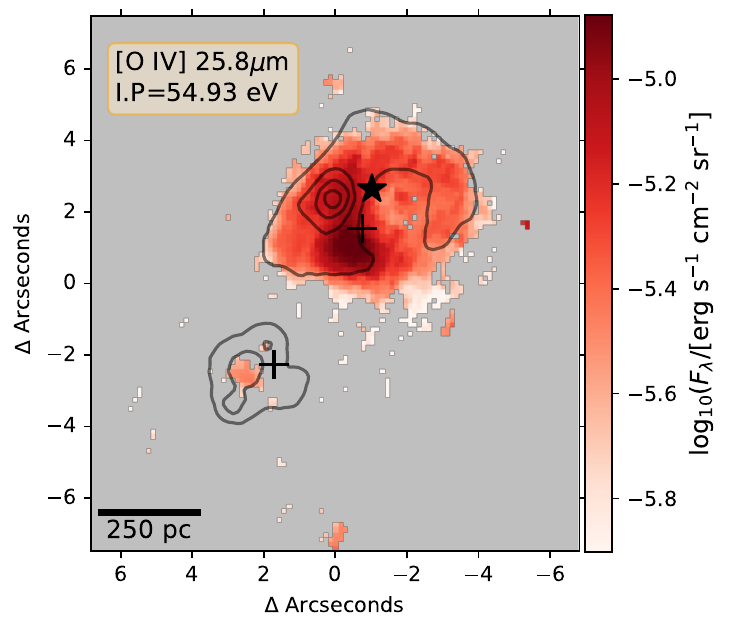}
    \includegraphics[width=0.32\linewidth]{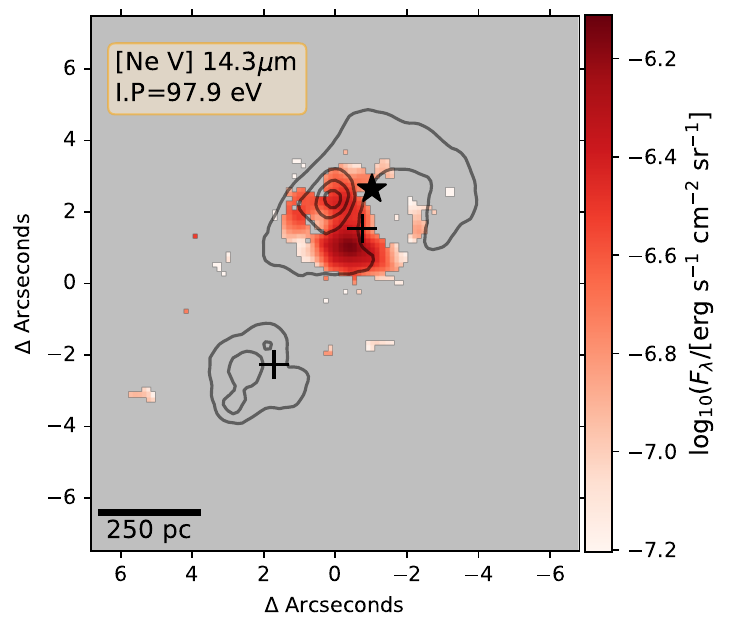}
        \caption{18\micron\ PSF convolved mid-IR emission line maps. The ionic emission presented here arise from ions that span a large range, $\sim 13-97$ eV, of ionization potential. The ionic emission maps are shown in order of increasing ionization potential, with blue, green, purple, and red colormaps to indicate the low, intermediate, high, and very-high ionization species respectively. To help identify the emission co-spatial with features of the galaxy, we overlay the approximate locations \citep[see Table 1 in][]{Hunt2025_MIRI1} of the SE and NW star-forming complexes (black crosses), and the position of the galaxy's ULX (black star). Additionally, we overlay contours of the optical H$\beta$ emission. We note the [O IV] map is shown in its native resolution.}
    \label{fig:line_maps}
\end{figure*}

\subsection{Coupled Simple Stellar Population, Ultraluminous X-ray Sources, and Intermediate Mass Black Holes}
\label{sec:model_descriptions_imbh}
To explore the contribution from ULXs and IMBHs, we make use of the coupled SSP, ULX, and IMBH models from \cite{Richardson2025}. The stellar contribution to the ionizing SED is derived from the Binary Population and Spectral Synthesis models \citep[BPASS;][]{Eldrige2016Bpass, Stanway2016Bpass}. BPASS includes three evolutionary pathways for binary systems (e.g., mass transfer, mergers, and Roche-lobe overflows) that extend the lifetimes of high-mass and helium stars. The source SEDs describing the ULX/X-ray binary contribution to the ionized gas emission come from \cite{Garofali2024}. Their analysis of the time evolution of the X-ray luminosity determined that the X-ray luminosity is the highest at 5 Myr, and that X-ray to extreme UV ratio is highest at 25 Myr, suggesting that the ULX contribution to the ionized gas emission dominates the stellar contribution at later times.

The IMBH SEDs used in the coupled SSP, ULX, and IMBH models of \cite{Richardson2025} models were originally constructed and described in \cite{richardson2022}. Because the SED of IMBHs are unconstrained \citep{Greene2020ARA&A..58..257G}, \cite{Richardson2025} chose to adopt the \texttt{qsosed} model \citep{Kubota2018}, which fixes many physical parameters to the values found in more massive AGN.. Using the same methodology as \cite{Garofali2024}, the IMBH SEDs are coupled with the BPASS SSPs for post-starburst ages up to 25 Myrs and for metallicities between 1-100\% Z$_{\odot}$. Additionally the fraction of the total ionizing continuum
attributed to the AGN SED, $f_{AGN}$, are included for $f_{AGN}$=[0.0, 0.04, 0.08, 0.16, 0.32, 0.5, 0.64, and 1.0].
For a fair comparison with the lowest metallicity shock models, we make use of the 5\% Z$_{\odot}$ metallicity coupled IMBH+ULX+SSP models. This metallicity is slightly greater than \izw's metallicity, which is between 2\%-3\% solar \citep{RickardsVaught2025}. 

\begin{deluxetable}{ccc}
\caption{Ionization potential energies, and transitions, of the ions analyzed in this work.}
\tablehead{ \colhead{Ion} & \colhead{Ionization Potential\tablenotemark{a}} & \colhead{Transition}
\\ \colhead{} & \colhead{(eV)} & \colhead{(\micron)}}
\startdata
H$^+$ & 13.59 & 0.4861 \\
O$^{+}$  & 13.61& 0.3726, 0.3728 \\
Ne$^{+}$ & 21.56 & 12.81 \\
S$^{2+}$ & 23.38 & 18.71 \\
He$^+$ & 24.58& 0.4471 \\
Ar$^{2+}$ & 27.63 & 8.99 \\
S$^{3+}$ & 34.86 & 10.51 \\
O$^{2+}$ & 35.12 & 0.4363, 0.4959, 0.5007 \\
Ne$^{2+}$& 40.96 & 15.55 \\
Ar$^{3+}$ & 45.81& 0.4711, 0.4741 \\
He$^{2+}$ & 54.42& 0.4686 \\
O$^{3+}$ & 54.93& 25.89  \\
Ne$^{4+}$& 97.90 & 14.32 \\
\enddata
\tablenotetext{a}{Ionization potential energies are obtained from Appendix D in \cite{Draine2011piim.book.....D}}
\label{tab:ionization_potentials}
\end{deluxetable}

\section{Results}
\izw's mid-IR spectrum is characterized by emission from ions with ionization potentials between 13 eV and 97 eV. The emission-line maps of hydrogen recombination and collisionally excited forbidden lines, constructed from the convolved MIRI datacubes\footnote{The [O IV] map originates from the native PSF MIRI cube.} are shown in Figure \ref{fig:line_maps}, where the colormaps, blue to green, purple, and red, indicate the ion's ionization energy (i.e., low, intermediate, high, and very-high).

\subsection{Low- and Intermediate-Ionization}
\label{sec:low_excitation_emission}
As shown in Figure \ref{fig:line_maps}, we map low- and intermediate-ionization emission from  \neii, \siii, \ion{Ar}{2}, \ariii. \neiii, \siv. Withe exception of \ion{Ar}{2}, which is only detected in the SE and at the position of peak hydrogen recombination intensity, the morphology of the low- and intermediate-ionization line emission arising from \siii, \siv, \ariii, \neiii, and \siv, are co-spatial with the morphology of recombination emission Hu$\alpha$ and Pf$\alpha$. The combination of collisionally excited lines (CELs) and recombination emission traces a bright HII region complex east of the ULX, a shell of ionized gas around the NW star-forming complex, as well as three ionized clumps at the location of the SE star-forming complex.

\begin{figure*}
    \centering
    \includegraphics[width=0.495\linewidth]{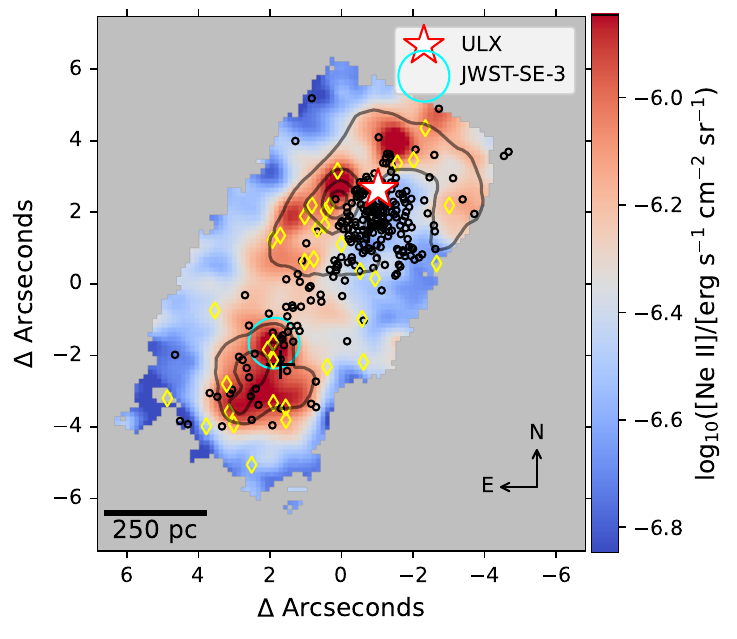}
    \includegraphics[width=0.495\linewidth]{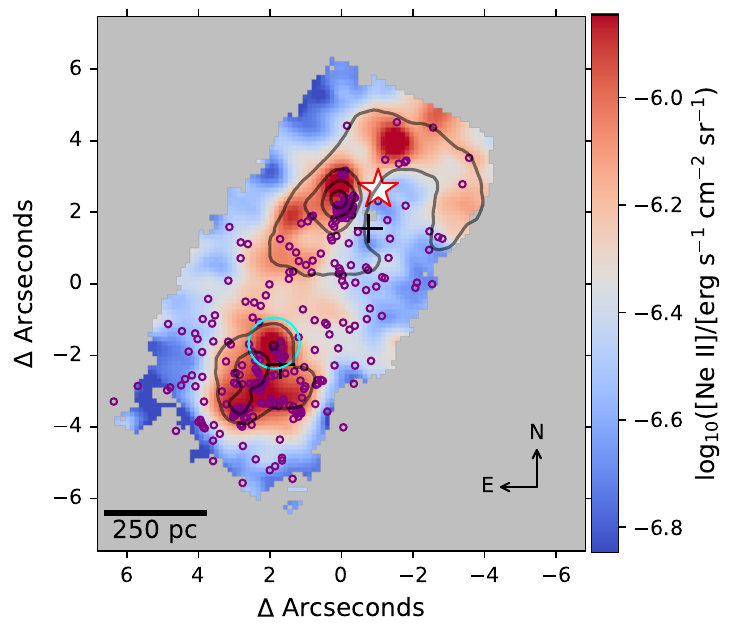}
    \caption{Location of Stars and Young Stellar Objects cataloged in \cite{Hirschauer2024} and \cite{Bortolini2024} with respect to the map of the \neii\ emission.  Left panel: Stars with ages greater than 0.1 Gyr and less than 1 Gyr (purple open circles). Right panel: Stars less than 30 Myr (black open circles) and YSO's (yellow diamonds).  In each frame we overlay contours of H$\beta$ emission, the approximate location of the star-forming complexes (black crosses), as well as the ULX (white star). The cyan circle encompasses the young stellar cluster JWST-SE-1 identified in \cite{Hunt2025_MIRI1}. Contrary to the SE \neii\ clump, no stars overlap with the position of the three [Ne II] clumps in the NW star-forming complex.}
    \label{fig:stars_gas}
\end{figure*}

In contrast to the ions of similar ionization potential (e.g., \siii) the \neii\ emission map shows that the brightest \neii\ emission in the NW star-forming complex does not share a morphology similar to the ionized gas shell traced by hydrogen recombination, but instead is centralized in three bright clumps along the ionized gas shell surrounding the NW star-forming complex. Two of the clumps have diameters roughly 1\farcs0, or $\sim$ 80 pc, while the smallest clump exhibits a diameter of 0\farcs6, or $\sim$ 50 pc. Although there is slight overlap, the brightest NW \neii\ clump is not centrally located with the volume of gas displaying intense Balmer emission (i.e., H II region). The \neii\ located in the SE star-forming region is co-spatial with the star-forming clusters, with the bright \neii\ emission matching the location of the metal-poor young stellar cluster JWST-SE-1 (cyan circle in Figure \ref{fig:stars_gas}) previously identified via its bright mid-IR continuum and its photometric similarities to models of young stellar clusters 
\citep[YSCs,][]{Hunt2025_MIRI1}. Despite this match to YSCs, the \neii\ knots in the NW complex are not co-spatial with other bright mid-IR continuum regions identified in \cite{Hunt2025_MIRI1}. 

Given the location of the \neii\ clumps along the ionized gas shell, the \neii\ may be arising from pre-main sequence young stellar objects (YSOs), whose formation have been triggered through interaction between expanding ionized gas shells and the surrounding cold gas \citep{Tosaki2007}. While the \neii\ may be too luminous for YSOs, these objects are known to generate pronounced mid-IR \neii\ emission through interactions between their proto-stellar outflows and the ISM \citep{Sacco2012}. To investigate the possibility of YSOs or other stellar objects as sources of the \neii\ clumps in Figure \ref{fig:stars_gas} we overlay on the \neii\ emission map the location of young YSOs, young (age$<$30 Myr) and evolved (0.1$<$age$< 1.0$ Gyr) stars identified using JWST observations across a combination of 8 filters covering the near-IR and mid-R \citep[see,][]{Hirschauer2024}. From this comparison, we find no YSOs, young or evolved stars at the centers of the \neii\ clumps, suggesting that the \neii\ emission is not arising from the effects of YSO outflows interacting with the ISM, or other stars. The lack of overlap 
does not exclude the possibility of embedded YSOs, although the lack of appreciable dust or H$_2$ emission at the location of the clumps \citep[see,][]{Hunt2025_MIRI2} 
implies that there is no appreciable embedded population. Nevertheless, we cannot rule out evolved stars as the source as they may be unseen due to severe crowding and brightness of \izw's NW star-forming complex \citep{Hirschauer2024,Bortolini2024}.  

Alternatively, it has been explored that \neii\ is a signature of diffuse, low density gas within low-metallicity environments \citep{Dimaratos2015,Polles2019,Tarantino2024}. Through \texttt{Cloudy} modeling of mid-IR lines around HII regions and WR stars, the studies of \cite{Dimaratos2015}, \cite{Polles2019}, and \cite{Tarantino2024}, have found that while the other mid-IR low- and intermediate-ionization lines are accurately reproduced, the \neii\ production falls short of observed values, in some cases, only producing 20\% of the observed flux \citep{Tarantino2024}. This excess in \neii\ with respect to photoionization models can be resolved by introducing a diffuse ionized medium in addition to the denser ionized medium \citep{Cormier2012, Polles2019}. However, this interpretation is unlikely due to the compact, clumpy morphology of the \neii\ emission. 

\subsection{High-Ionization Emission}
\label{sec:high_excitation_emission}
\begin{figure*}
    \includegraphics[width=0.5\textwidth]{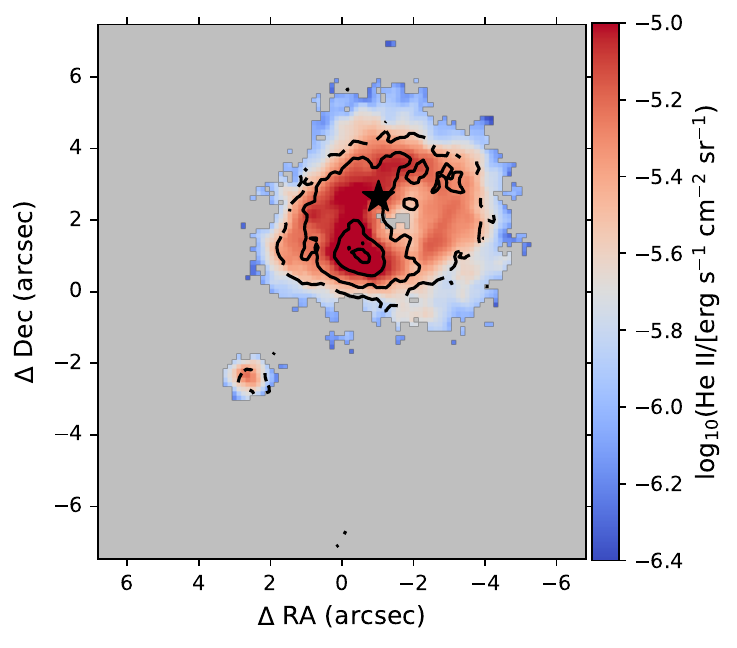}
    \includegraphics[width=0.5\textwidth]{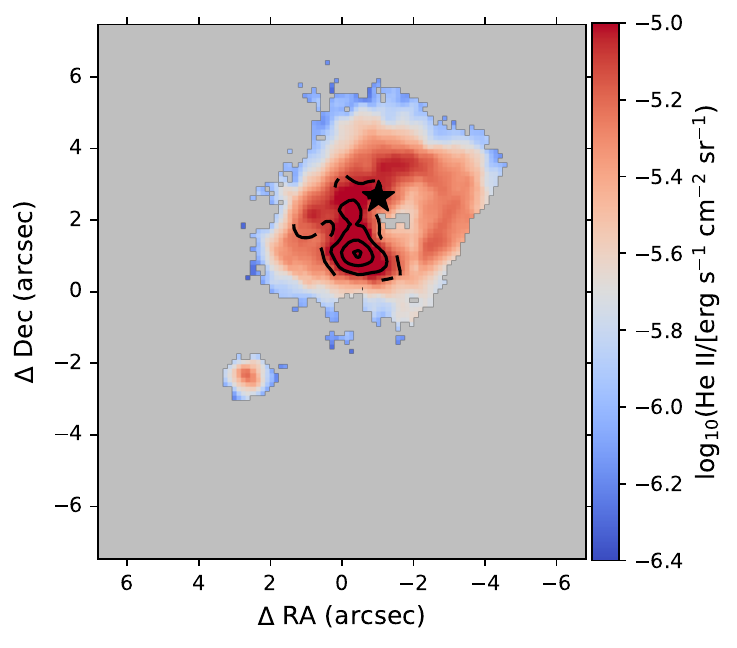}
    \caption{Map of the HeII emission, within the MIRI/MRS footprint, with superimposed the contours of \oiv\ (left-panel) and \nev\ (right-panel). The peak of the high excitation mid-IR emission is co-spatial with the peak of He II emission. The black star indicates the position of \izw's ULX.}
    \label{fig:contours}
\end{figure*}

The highest 
ionization emission from \oiv, and \nev\ traces and peaks at the southeastern edge of the ionized gas shell. First, we highlight the \oiv\ and \nev\ emission arising from O$^{3+}$ and Ne$^{4+}$. Exciting these ions require energetic photons greater than 54 eV and 97 eV respectively. This emission is tracing the highest ionization gas volume within the galaxy. As shown in Figure 4 of \cite{RickardsVaught2025}, the morphology of He II and \oiv\ are similar due to their similar ionization potential of $\sim 54$ eV.  We show in Figure \ref{fig:contours} the morphology of the optical He II and mid-IR \oiv\ emission relative to the location of the ULX. As expected by their similar ionization potentials, we observe that the \oiv\ and \heii\ emission peak at the same location within the ionized gas. 

\begin{figure*}
    \centering
    \includegraphics[width=0.495\linewidth]{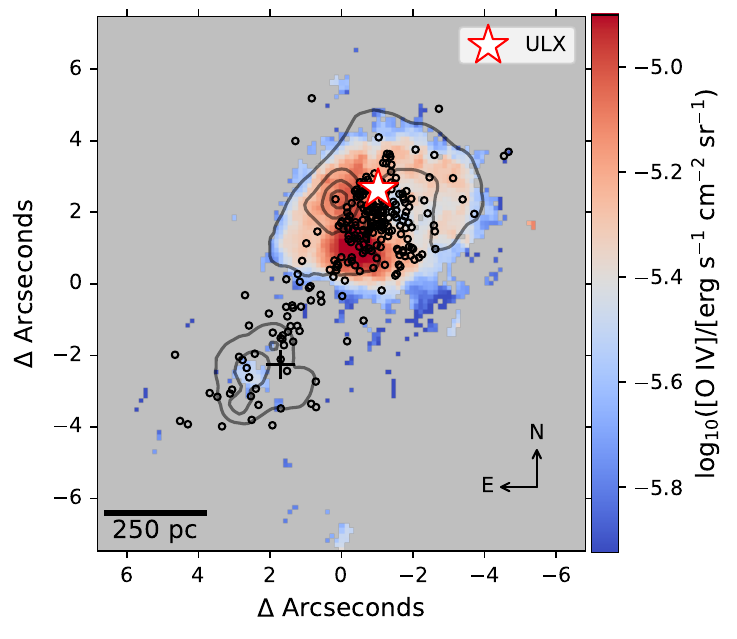}
    \includegraphics[width=0.495\linewidth]{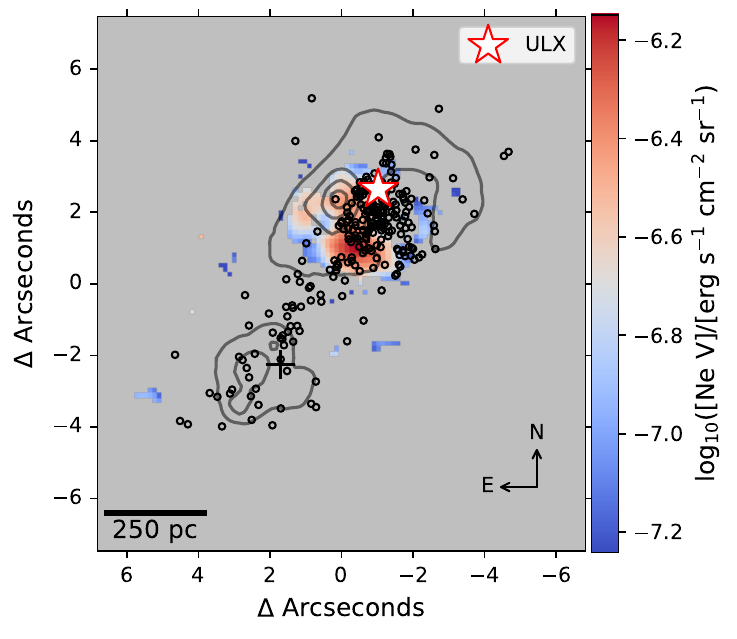}
    \caption{Similar to Figure \ref{fig:stars_gas}, we overlay the young stars identified in \citep{Bortolini2024} atop the \oiv\ (left panel) and \nev\ (right panel) emission. The peak \nev\ emission is not co-spatial with the highest density of young stars in the NW star-forming complex.}
    \label{fig:stars_gas_high}
\end{figure*}

We perform the same comparison between \heii\ and \nev\ in Figure \ref{fig:contours}, similar to \oiv\ the \nev\ emission peaks at the same location as \heii. The location of peak high-ionization emission is separated by $\sim$150 pc from the location of the ULX.  In Figure \ref{fig:stars_gas_high}, we show the \oiv\ and \nev\ emission relative to the young stars identified in \cite{Hirschauer2024} and \cite{Bortolini2024}. Interestingly, the peak of both emission lines is not co-spatial with the majority of young stars which inhabit the NW stellar cluster. A map of \izw's \nev\ emission was presented in \cite{ArroyoPolonio2025}, and was quoted a spatial extent of 1\farcs8 ($\sim$ 160 pc). However, likely due to different data reduction, line-fitting methods and convolution to 18\micron\ PSF, we measure a spatial extent of 3\farcs0 ($\sim$ 260 pc), indicative of a highly extended hard radiation field. We observe that the \nev\ nebulae covers a smaller portion of the galaxy than He II, but with the \nev\ emission peaking in the same location as the gas with the strongest He II emission. Note there is no \nev\ line the SE, unlike \oiv. In Section \ref{sec:sources}, we explore potential sources of this high ionization emission. 

\subsection{Ionization Parameter}
The ionization state of ISM gas can be quantified by the ionization parameter, $q$, which is a measure of the ionizing photon flux per hydrogen density \citep{Kewley2019}. In the Stromgren Sphere approximation of HII regions, the ionization parameter is defined as $q=Q($H$^{+}$)/$4\pi R_{s}^2n_{H}$, or the dimensionless parameter $\mathcal{U}=q/c$, where $Q$(H$^{+}$) is the rate of ionizing photons above 13.6 eV, $R_{s}$ is the radius of the ionized volume (or radius of the illuminated cloud in the case of AGN), $n_{H}$ the hydrogen density, and $c$ is the speed of light. In practice, the ionization parameter is difficult to measure directly \citep{Kreckel2019}, because volumes of ionized gas can exhibit a range of non-spherical morphologies and inhomogeneous densities \citep{Hill1978HII_Shocks,Wood_hii_region_morph1989ApJS...69..831W,McLeod2016Orioin,Mendez-Delgado2023}. 

\begin{figure*}[t]
    \centering
    \gridline{\fig{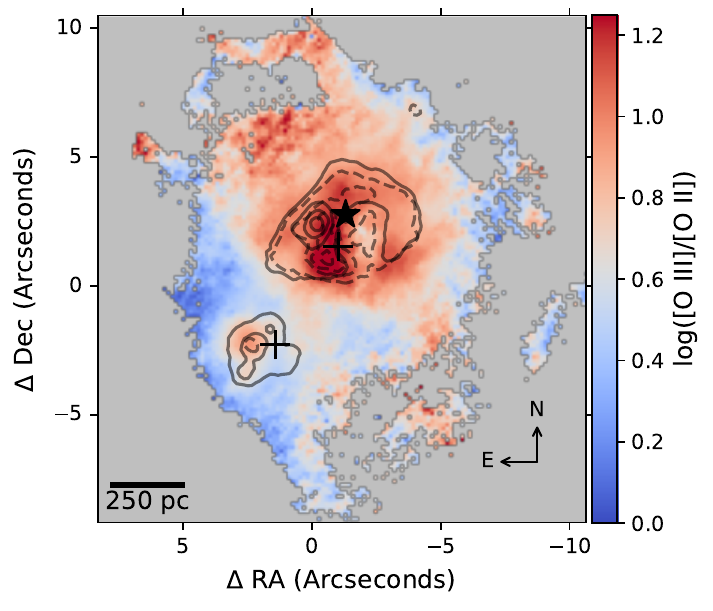}{0.515\textwidth}{}
            \fig{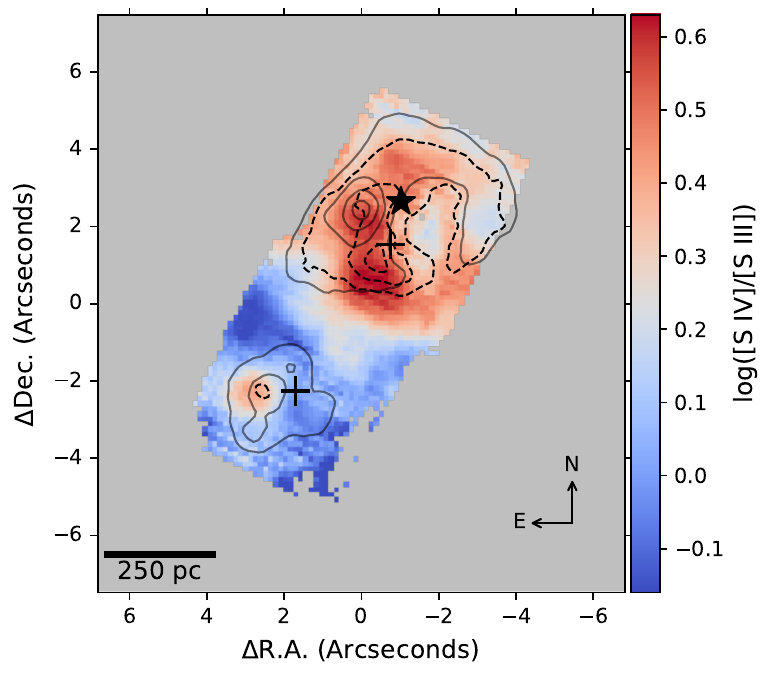}{0.5\textwidth}{}}
            \gridline{\fig{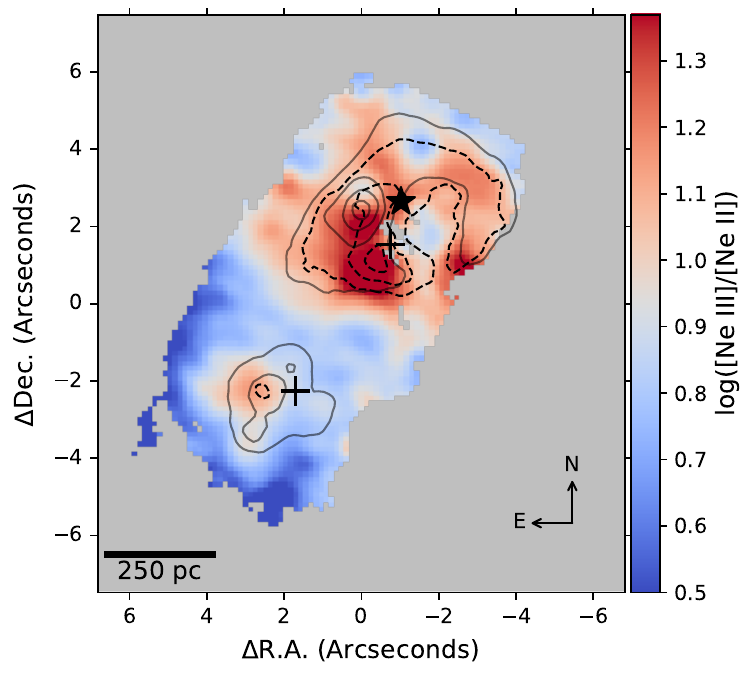}{0.49\textwidth}{}}
    \caption{Maps of emission line ratios that correlate with the ionization parameter, logU. Panels $a-d$ show log$\mathcal{U}$ derived using \oiiioii, \sivsiii, \neiiineii, and \nev/\neiii. In all panels we overlay contours of H$\beta$ (solid-black) and \heii\ (dashed-black) emission. We also indicate the approximate location of the star-forming complexes (black crosses) and the ULX (black star).}
    \label{fig:maps_of_ip}
\end{figure*}

Towards inferring a qualitative measurement of the ionization parameter, we use the commonly used emission-line ratio \oiiioii. The \oiiioii\ ratio involves transitions from the same element but with different ionization potentials, thus acting as indirect tracers of the gas ionization parameter \citep{Kewley2019}.  We show in Figure \ref{fig:maps_of_ip} the emission line ratio maps for \oiiioii. In the \oiiioii\ map we observe moderate values of \oiiioii\ extending approximately 250-300 pc northeast of the NW star-forming complex, as well as in a filament structure that extends even further $\sim 500$ pc.

For mid-IR line tracers of the ionization parameter, we also show in Figure \ref{fig:maps_of_ip} the emission line ratio maps for \neiiineii, and \sivsiii. While the strength of these ratios can be degenerate with other properties (e.g., metallicity, density, stellar age) or hardness of the radiation field \citep{Feltre2016,richardson2022, Garofali2024,Richardson2025}, we compare these line-ratios to \oiiioii\ to discern how well the mid-IR lines may trace the ionization parameter. Generally, the three line-ratio maps show that the ionization parameter in \izw\ varies across its surface, and that the location with the highest ionization parameter is located south of the peak H$\beta$ emission, and offset from the location of the ULX. The ionization parameter around the NW star-forming complex displays inhomogeneities in and around the location of the compact collection of young stars \citep[$\sim10$~Myr,][]{Hirschauer2024}; the ionization parameter is strongest within the ionized gas shell, and drops to lower values within the cavity. Along the arc of the ionized gas shell, as shown by the H$\beta$ contours, the \neiiineii, map show compact regions with lower \neiiineii values to the immediate surrounding. The source of these pockets is the enhanced \neii\ emission discussed in Section \ref{sec:low_excitation_emission}. In contrast to \neiiineii, the \oiiioii\ and \sivsiii\ maps vary in a relatively smooth way.

\subsection{Ionizing Photons \label{sec:res_ionzing_photons_regions}}
The ionizing photon rates, photon s$^{-1}$, of hydrogen and doubly-ionized helium, $Q$(H$^{+}$) and $Q$(He$^{2+}$) respectively, can be useful indicators of the underlying ionization sources, as relative amount of $Q$(He$^{2+}$) to $Q$(H$^{+}$) will be larger for sources with a harder ionizing spectra. The ionizing flux rates for $Q$(H$^{+}$) and $Q$(He$^{2+}$) were inferred from the recombination rates required to explain the observed H$\beta$ and \heii\ emission. In theory we could also calculate $Q$(He$^{+}$) from \ion{He}{1} $\lambda$4471\AA. However, this line may be biased towards lower intensities due to stellar absorption \citep{Izotov1998ApJ...497..227I}. In practice, the \ion{He}{1} emission lines that are less affected by stellar absorption and therefore better suited for estimating $Q$(He$^{0}$) lie redward of the KCWI wavelength range. Hence, we do not calculate $Q$(He$^{+}$).

\begin{figure*}
    \centering
    \includegraphics[width=0.49\linewidth]{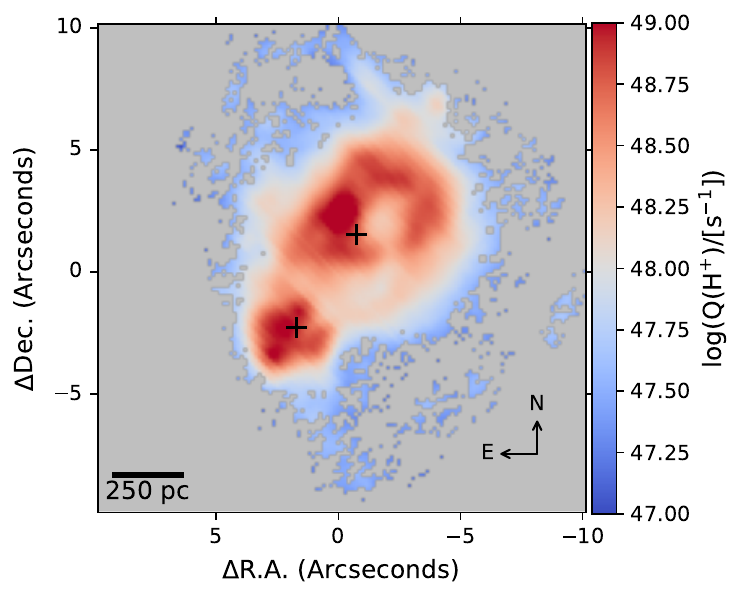}
    \includegraphics[width=0.49\linewidth]{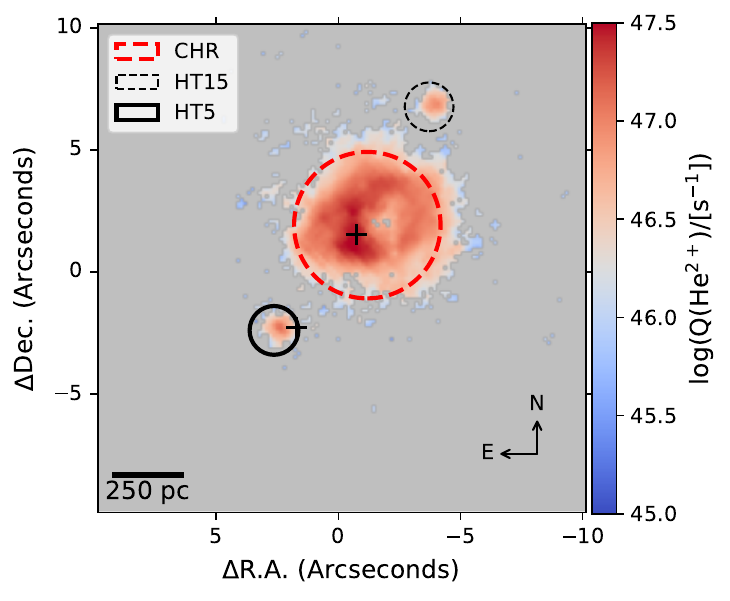}
    \caption{Maps of the hydrogen and doubly-ionized helium ionizing flux.}
    \label{fig:maps_of_ionizing_flux}
\end{figure*}

We convert the H$\beta$ and \heii\ line fluxes to luminosities assuming a distance of 18.2 Mpc \citep{Aloisi2007}. For the gas physical conditions needed to calculate the emissivities and recombination coefficients (assuming case B recombination\footnote{We explored Case A recombination, and find the ionizing flux rates are increased by a factor of $\sim2$}) within PyNeb, we make use of the electron density measured from both \oii$\lambda3726$/$\lambda3729$ and  [\ion{Ar}{4}]$\lambda4740$/$\lambda4711$, and the electron temperature measured from \oiii $\lambda4363$/$\lambda5007$, from \citep{RickardsVaught2025}.  We show in Figure \ref{fig:maps_of_ionizing_flux} the resulting  maps of $Q$(H$^{+}$) and $Q$(He$^{2+}$).

The peak value of $Q$(H$^{+}$) is co-spatial with a collection of H II regions identified in the NW star-forming complex with VLA radio continuum imagining \citep{Cannon2005}. The $Q$(He$^{2+}$) map shows that the helium ionizing photon rate peaks in three distinct regions of the galaxy: the SE star-forming complex, around the NW star-forming complex, and in a region NW of the two star-forming complexes \citep[i.e., HT5, CHR, and HT15;][]{Hunter1995ApJ...452..238H,RickardsVaught2021}. Additionally, the location of the peak of $Q$(He$^{2+}$) (09:34:02.048 $+$55:14:26.805) in the NW is not co-spatial with the location of the peak $Q$(H$^{+}$). The total helium ionizing flux, $Q$(He$^{2+})_{\rm{tot}}$, measured across the three He II emitting regions is $Q$(He$^{2+})_{\rm{tot}}=1.6\times10^{50}$ photon s$^{-1}$, and is only marginally higher than the value of $Q$(He$^{2+})_{\rm{tot}}=1.3\times10^{50}$ photon s$^{-1}$ reported for He II emission originating in the NW star-forming complex only \citep{Kehrig2015ApJ...801L..28K}.

\subsection{Exploring the Source(s) of High-Ionization Emission \label{sec:sources}}
The source(s) responsible for the \izw's high-ionization He II emission is a longstanding mystery and is now complicated by the recent detection of mid-IR \nev\ emission \citep{Hunt2025_MIRI1}. In the following, we first infer the ionizing flux and emission-line ratios to explore potential ionizing mechanisms.

\subsubsection{Metal-Poor Stellar Populations, Very Massive Stars and Wolf-Rayet Stars}\label{sec:ionsource-stars}
Towards understanding the source(s) producing all of the very-high ionization emission, we next integrate $Q$(H$^{+}$) and $Q$(He$^{2+}$) in the spaxels where \nev\ is detected at S/N $>5$ (see \nev\ map in Figure \ref{sec:emission-line_fitting}), to compare to the SB99 models. This co-addition results in total values of 2.0$\times 10^{51}$ photon s$^{-1}$ and 5.1$\times 10^{49}$ photon s$^{-1}$ for $Q$(H$^{+}$) and $Q$(He$^{2+}$) respectively. To investigate the potential contribution of simple stellar populations, we compare these measured rates to the theoretical ionizing fluxes derived from the SB99 models described in Section \ref{sec:model_descriptions_sb99}. We find that the predicted Q(He$^{2+}$) from SB99 models whose metallicities match the metallicity of \izw, across ages 1.0 Myr to 25.1 Myr, does not reach the integrated value of $Q$(He$^{2+}$) measured here. Across the SB99 models at \izw\ metallicity, the predicted helium ionizing flux peaks at a value of Q(He$^{2+}$)=3.01$\times 10^{48}$ photon s$^{-1}$ at 1.6 Myr. Ignoring that the photon escape fraction can be as high as 40\% \citep{Pequignot2008A&A...478..371P}, the predicted Q(He$^{2+}$) is nearly an order of magnitude less than the measured Q(He$^{2+}$) integrated across the spaxels with significant \nev\ emission, and two orders of magnitude less than the total helium ionizing flux of the NW star-forming complex. 

Several studies have invoked the presence of low-metallicity and/or pristine (ie., zero-metallicity) VMS as source for high-ionization emission \citep{Wofford2014, Kehrig2015ApJ...801L..28K, Wofford2021}. To explore VMS, we use the SB99 models produced by \cite{Hawcroft2025} for a population of stars arising from Kroupa IMF with upper mass limit of 300$M_{\odot}$, and range of metallicities. Comparing that with our observed rates, we find that a 4.0 Myr population of metal-free stars are able to reach the observed Q(He$^{2+}$). However, despite reaching the desired Q(He$^{2+}$), the same models produce a value of Q(H$^{+}$) an order of magnitude higher than the value measured here. If we were to assume that Q(H$^{+}$) is artificially lower due to a meaningful escape fraction, there remains the issue that conditions in \izw\ are unlikely to support such a massive population of metal-free stars, as the galaxy does not host metal-free gas.  Additionally, the cluster mass may be large enough to support the required number of VMS. Using models of $Z=0.03Z_{\odot}$ massive O stars \citep{Kudritzki2002}, \cite{Kehrig2015ApJ...801L..28K} estimated that 10-20 300 $M_{\odot}$ stars are needed to produce the requisite helium ionizing flux, but the cluster mass needed to produce such a population is 10-20 times higher than the cluster mass of the NW star-forming complex \citep[$M_{*,NW}=2.9\times10^5 M_{\odot}$,][]{Stasinka1999A&A...351...72S, Kehrig2015ApJ...801L..28K}. However, a study by \cite{Annibali2013} reports a higher mass for the NW region, $M_{*,NW}\approx 6\times10^6 M_{\odot}$, compatible with the estimates of \cite{Kehrig2015ApJ...801L..28K}.

Another alternative source for the very-high excitation emission is a population of metal-poor WR stars. WR stars are a short-lived phase \citep[$\sim$5 Myr;][]{Crowther2007ARA&A..45..177C} of massive star evolution. WR stars are undergoing mass-loss, powering radiation-driven winds. WR stars with very low-metallicity have significantly reduced mass loss rates and are more likely to allow high ionization flux to escape their atmospheres \citep[][]{Crowther2006A&A...449..711C,Hawcroft2025}. From \textit{Spitzer}, the 0.2$Z_{\odot}$ SMC WR star AB7 was shown to drive a large ($\sim$ 10 pc) \oiv\ and \nev\ nebula \citep{Tarantino2024}. For these reasons, \cite{Hunt2025_MIRI1} compared the mid-IR \oiv/\neii\ and \nev/\neiii\ emission line ratios of AB7 to those observed in integrated regions in \izw\ as well as to ratios predicted from the \cite{Richardson2025} IMBH models, finding that SMC-like WR stars are possible sources of the galaxy's very high ionization. However, the number of such stars needed to produce the observed emission was not determined. We stress that the metallicity of \izw\ ($\sim$3\% $Z_{\odot}$) is approximately seven times lower than that of the SMC ($\sim$20\% $Z_{\odot}$).

To estimate the number of SMC-like WR stars, we compare the \heii\ and \nev\ luminosities to those measured for AB7. 
Comparing \izw's \nev\ luminosity, L(\nev)$_{IZw18}$ $\sim 1\times10^{38}$ erg s$^{-1}$, to the luminosity of \nev,  L(\nev)$_{AB7}$ $\sim 8\times10^{35}$ erg s$^{-1}$, around SMC AB7 \citep{Tarantino2024}, we estimate that between 130 and 1300 SMC-like WR stars would be needed to produce the observed \nev\ luminosity. 
Integrating the \heii\ emission in the pixels with \nev\ emission, the \heii\ luminosity in the highest excitation gas is L(\heii)$_{IZw18}$$\sim$ $6\times10^{37}$ erg s$^{-1}$. Compared to the \heii\ luminosity for SMC-AB7, L(\heii)$_{AB7}$ $\sim 3\times10^{36}$ erg s$^{-1}$ \citep{Naze2003A&A...408..171N}, approximately 19 SMC-like WR stars would be needed to produce the He II emission where \nev\ is detected. 
A recent study by \citet{Sander2026} identified a new class of WR stars, WN/WO, which may be more prevalent at low metallicities. Spectral modeling suggests that these stars could produce $\sim$85\% more photons capable of ionizing Ne$^{3+}$ to Ne$^{4+}$ than WN-type stars.
Even with this increase, at least 70 WN/WO type stars are needed to produce the \nev\ emission in \izw. However, for both AB7-like and WN/WO-type stars, the number of WR stars required to reproduce the observed \nev\ luminosity is inconsistent with that inferred from the \heii\ luminosity, assuming that both lines are powered entirely by WR stars. 

To further explore the potential presence of WR stars, we search for evidence of broad \heii\ emission line. For this analysis, we integrate the KCWI spectra across spaxels with significant (S/N $> 10$) \nev\ emission. The resulting \heii\ emission line is shown in Figure \ref{fig:int_nev_heii_spectrum}. We fit the \heii\ emission line with a single Gaussian fit, and visually confirm that the line does not require a broader second component. A result consistent with the profile of \ion{He}{2}$\lambda$1640 line fitted in \cite{Mingozzi2022} and \cite{Mingozzi2024}. Despite this, the expected wind strengths arising from metal-poor WR stars range from very weak to none \citep[e.g.,][]{Sander2026}. To rule out a weak contribution, we compare the fitted line profile to the profile expected from the instrumental resolution, and thermal broadening calculated using $\sigma^2_{th}=KT_{\rm{e}}/m_{\rm{H}}$, where $K$ is the Boltzmann constant, $m_{\rm{H}}$ is the mass of hydrogen, and  $T_{\rm{e}}$ is the electron temperature. We assume an electron temperature of 20,000 K \citep{Kehrig2016, RickardsVaught2025}. This comparison shows that the observed line profile is nearly indistinguishable from the line profile due to instrumental and thermal effects, suggestive that we are limited by instrumental constraints: if there are winds they're not detectable with our KCWI data
Due to the lack of WR wind signatures combined with the large number of SMC-like WR stars needed to produce the \nev\ emission relative to those needed to produce the He II, WR stars are likely not the source of high excitation emission in \izw.

\subsubsection{Shock Excitation \label{sec:shock_excitation}}
\begin{figure*}
    \centering
    \includegraphics[scale=0.5]{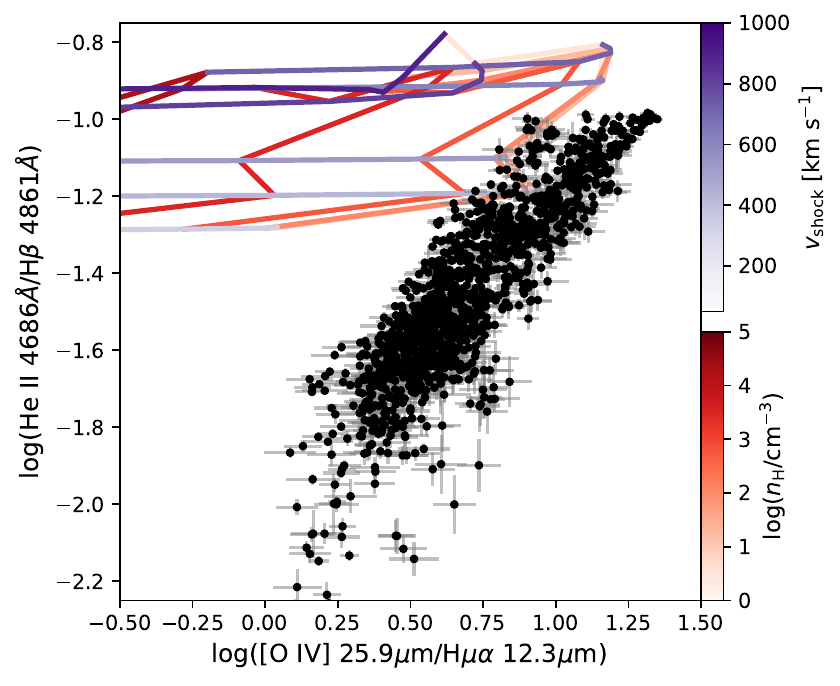}
    \includegraphics[scale=0.5]{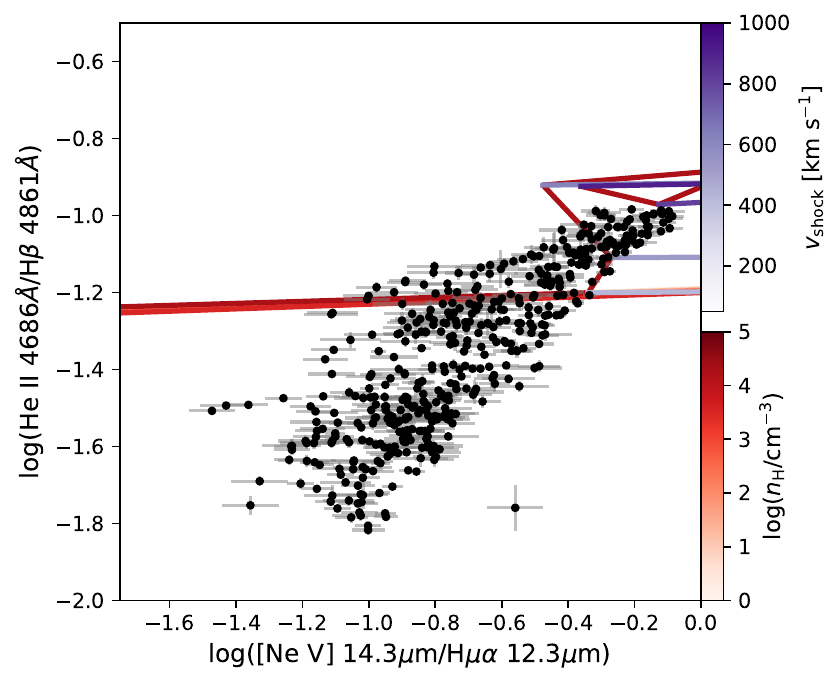}
    \caption{Comparison of He II, \oiv, and \nev\ with the \cite{flury2024} shock models.}
    \label{fig:shock_line_ratios}
\end{figure*}

\begin{figure}
    \centering
    \includegraphics[width=\linewidth]{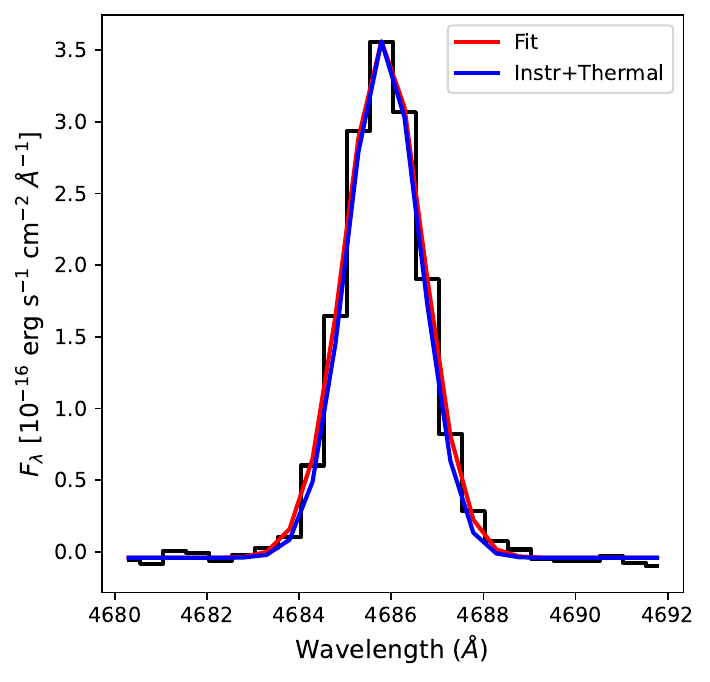}
    \caption{Integrated \heii\ emission profile from spaxels with \nev\ emission. The width of the He II line is consistent with the combined width due to instrumental resolution and thermal broadening, which suggests no broadening originating from stellar winds.}
    \label{fig:int_nev_heii_spectrum}
\end{figure}

Both slow and fast radiative shocks have been proposed as possible sources of the \heii\ and optical \nev\ emission in \izw\ \citep{Thuan1999A&AS}. Recently, \cite{Hunt2025_MIRI1} explored whether the \cite{flury2024} shock models could describe the mid-IR lines from integrated apertures across \izw\ and found that they could not explain the emission. However, the emission-line ratios explored in \cite{Hunt2025_MIRI1} compared mixed species (i.e., \siv/\neiii). Emission-line ratios between mixed species computed from models are sensitive to the assumed elemental abundance patterns, and it is uncertain if elemental abundances determined in metal-rich systems uniformly scale down to low-metallicities. To explore a connection between shocks and the very-high ionization emission, we compare the observed emission line ratios \heiihb, \oiv/\hhuma, and \nev/\hhuma\ to those predicted from the shock models of \cite{flury2024} described in Section \ref{sec:model_descriptions_shocks}. We choose these line ratios as they best represent the hardness of the radiation field, and avoid any potential biases from model assumed abundance scaling patterns. We show this comparison in Figure \ref{fig:shock_line_ratios}. We find that with the exception of a minor overlap with the highest intensity emission, shock models are unable to reproduce the majority of the observed emission high-ionization emission line ratios, suggesting that they are not a major contribute to the ionized gas.

Of the shock models that do overlap with the highest line-ratios, the velocity of shocks required exceeds 100~km~s$^{-1}$. Investigations into the kinematics of the high-ionization emission in \izw\ have been
carried out by \cite{ArroyoPolonio2025} and Hunt et al. (submitted to ApJ). The high spectral-resolution observations of the optical \heii\ emission line performed by \cite{ArroyoPolonio2025} result in a velocity dispersion measurement of $\sim25$~km~s$^{-1}$ for the \heii\ emission integrated over the NW star-forming complex, reaching $\sim40$~km~s$^{-1}$ in the spaxels which are co-spatial with the spaxels containing \nev\ emission. From the MIRI/MRS observations of \izw, Hunt et al. (submitted to ApJ) measure a median velocity dispersion of $\sim34$~km~s$^{-1}$ for \nev, similar to the optical \heii\ kinematics. However, because of MIRI/MRS instrumental FWHM for \oiv\ is $\sim100$~km~s$^{-1}$, Hunt et al. (submitted to ApJ) were unable to measure any enhanced velocity widths at the location of \oiv. Overall, although high-velocity shock models can explain a small fraction of the high-ionization emission, high-velocity shocks are not supported by the available observations of \izw. 

\subsubsection{Intermediate Mass Black Holes}
\begin{figure*}
    \centering
    \includegraphics[width=0.45\textwidth]{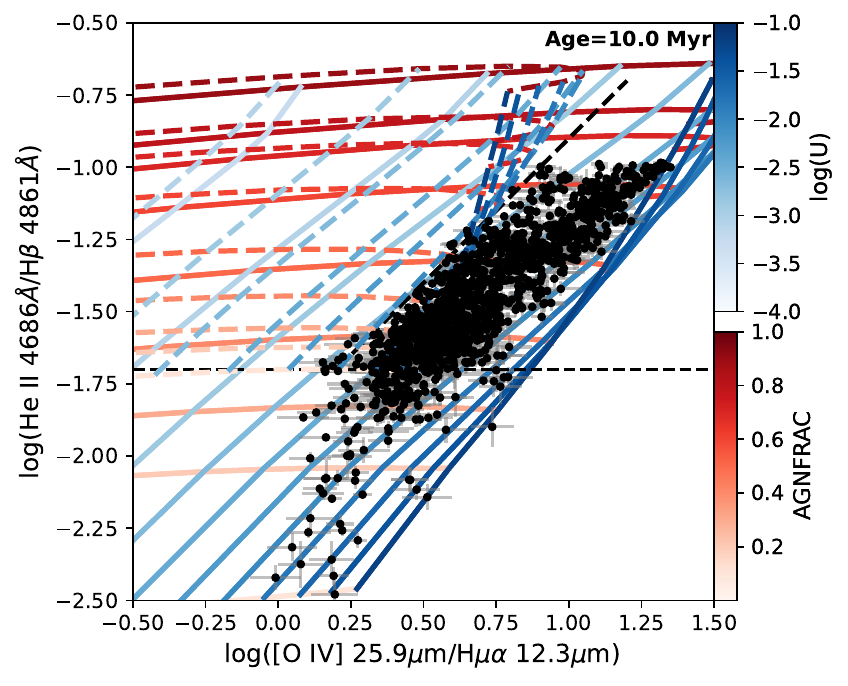}
    \includegraphics[width=0.45\textwidth]{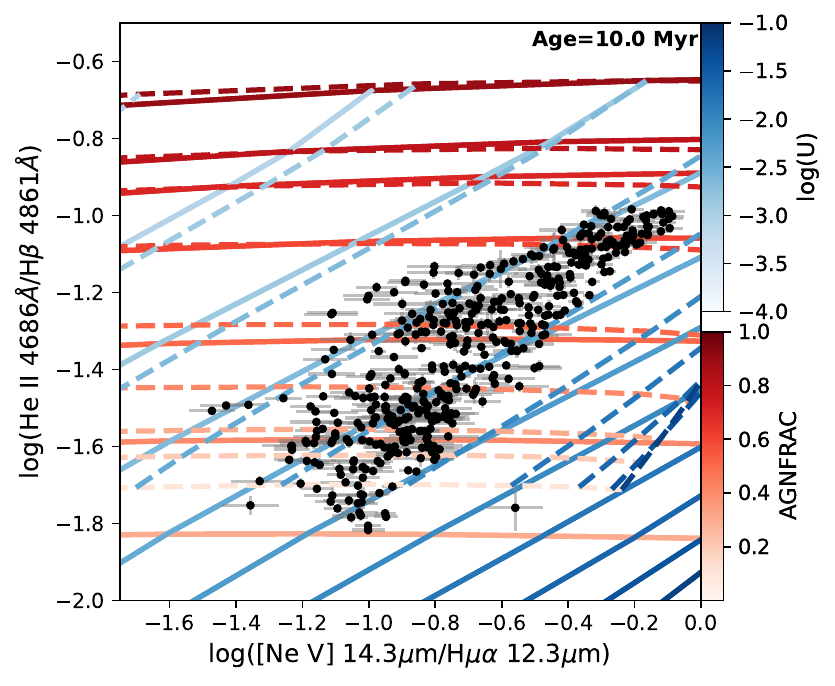}
    \caption{Comparison of He II, \oiv, and \nev\ with the \cite{Richardson2025} IMBH models. Left panel: \heiihb\ vs \oiv/\hhuma, Right panel: \heiihb\ vs \nev/\hhuma. In each panel we overlay in solid lines the  5\% $Z_{odot}$, 10 Myr SSP+ULX, and $10^5 M_{\odot}$ IMBH model. The dashed line conveys the 1\% $Z_{\odot}$, 25 Myr SSP+ULX, and $10^5 M_{\odot}$ IMBH model explored in \citep{Hunt2025_MIRI1}. The black dashed line in the left panel indicates the maximum contributions from a 25 Myr SSP+ULX model with 0\% AGN fraction (i.e., no IMBH).}
    \label{fig:IMBH_line_ratios}
\end{figure*}

We show in Figure \ref{fig:IMBH_line_ratios} the comparison of a SSP plus ULX and IMBH model from \citep{Richardson2025} to the observed emission line ratios: \heiihb, \oiv/\hhuma, and \nev/\hhuma. The models shown consist of a 10~Myr SSP+ULX, IMBH mass of $\log(M_{BH}/M_{\odot})=5$, and a hydrogen density of $n_H=100$ cm$^{-3}$ that is slightly higher than the value of $n_H=40$ cm$^{-3}$ reported by \cite{Lebouteiller2013}, but consistent with the densities inferred from the [\ion{O}{2}] doublet reported in \citep{RickardsVaught2025}.

From our comparison, we find that the IMBH model adequately spans the observed line-ratios. Although we show the 10 Myr here, each of the IMBH models with SSP+ULX ages between 1 Myr to 25 Myr are able to reproduce the observed emission. The model includes three black-hole seeding mechanisms: population III stars, run-away stellar mergers, and direct collapse. Of the three seeding mechanisms we note that run-away stellar mergers require stellar densities of 10$^4$ -10$^5$ $M_{\odot}$ pc$^{-2}$ which is higher than \izw\ ($\sim 10^2$$M_{\odot}$ pc$^{-2}$), however the current conditions in \izw\ does not track the history of the BH and the seed could have formed much earlier in cosmic time. We explored varying the hydrogen density and the remaining black-hole seeding mechanism (e.g., population III stars and direct collapse BHs), and find that the variety of models spanning log(U), f$_{AGN}$, age, and $n_H$ can all reproduce the emission line ratios. 

\begin{figure*}
    \centering
    \includegraphics[width=0.45\textwidth]{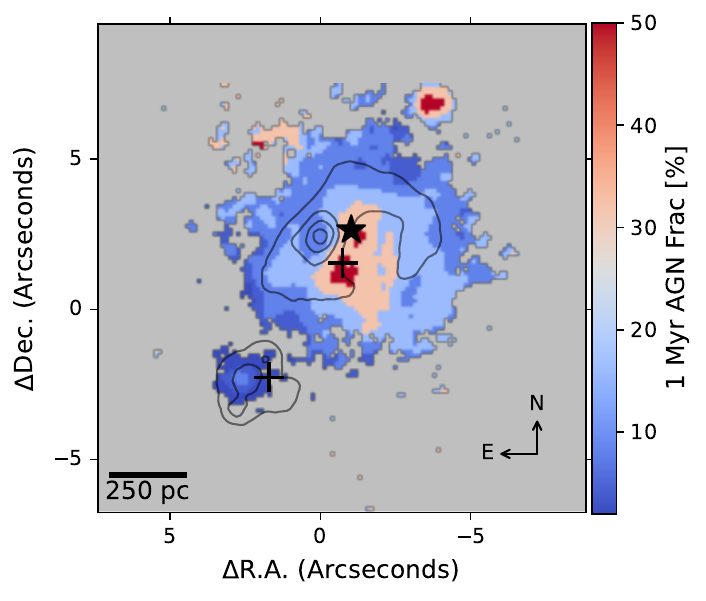}
    \includegraphics[width=0.45\textwidth]{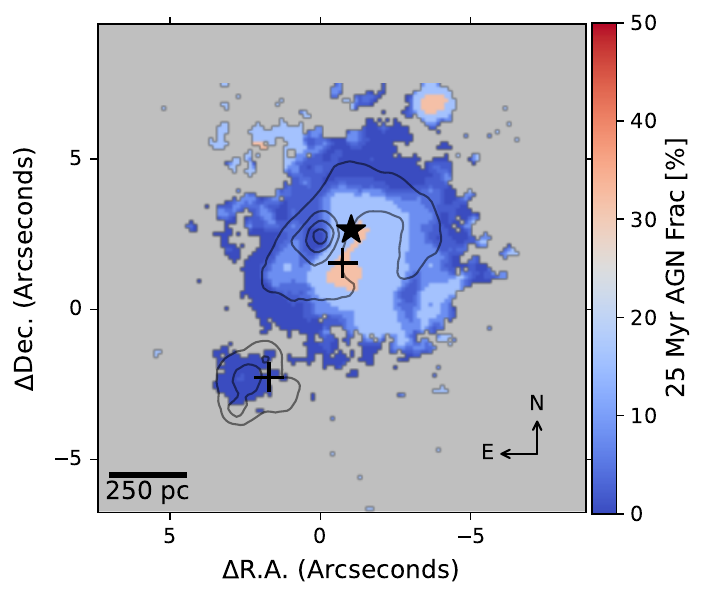}
    \includegraphics[width=0.7\textwidth]{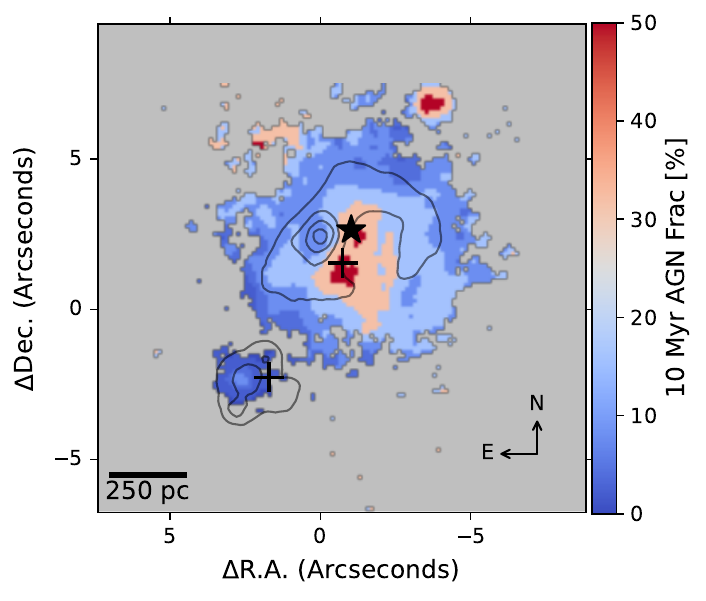}
    \caption{Map of the AGN fraction of ionized photons required from an AGN-IMBH to produce the observed \heiihb. We overlay the location of \izw's ULX (black-star), as well as the the ionized gas shell traced by H$\beta$ (black-contour). Age of the SSP increases left to right from 1, 10, and 25 Myr.}
    \label{fig:agn_mask}
\end{figure*}

The spaxels with the highest \heiihb, \oiv/\hhuma, and \nev/\hhuma\ ratios require models with AGN fraction $f_{AGN}$ between 32\% and 50\%. We stress that the absolute value of $f_{AGN}$ defined in \citet{Richardson2025} models (i.e., the fraction of the total ionizing continuum
attributed to the AGN SED) is mostly degenerate with the stellar population age and the IMBH mass. 
However, $f_{AGN}$ generally scales with the \heiihb\ and \nevhua\ ratio (see Figure~\ref{fig:IMBH_line_ratios}, right panel) such that we can use the observed \heiihb\ to trace the spaxels within the galaxy that would need higher contribution from an IMBH to produce its \heii\ emission. We show this variation of $f_{AGN}$ in Figure~\ref{fig:agn_mask}, where we display the $f_{AGN}$ map for the 1, 10 and 25 Myr models. Qualitatively, $f_{AGN}$ exhibits a radial gradient, decreasing from peak values in the central He II nebula. We find that $f_{AGN}$ peaks in four locations in the NW: nearly at the same location of the ULX; $\sim$ 150~pc SE from the ULX (09h34m01.95s +55d14m28.19s) and where there is sparse \nev\ emission; further northwest at the location of the He III region HT15 \citep[see;][]{RickardsVaught2021}, and 500 pc northeast of the NW stellar complex (09h34m02.27s +55d14m31.49s); and where the \nev/\neiii\ peaks, as shown in Figure \ref{fig:maps_of_ip} (09h34m01.99s +55d:14m:26.97s). 
The region HT15 is not covered by the MIRI observations, so we cannot say if the region has \nev\ emission. 

We do not detect [\ion{Ne}{6}], which could be expected given the high-ionizing flux produced by an IMBH. To check whether the non-detection of [\ion{Ne}{6}] is expected under the observational constraints, we compare the predicted [\ion{Ne}{6}] to the 5$\sigma$ upper limits. We find that the expected [\ion{Ne}{6}] emission predicted across the full range of IMBH parameters (e.g., $M_{BH}$, $f_{AGN}$, $N_H$) lie below our upper limits. This further supports that the IMBH models are consistent with the mid-IR emission of \izw.

\section{Discussion}
In Section~\ref{sec:sources}, we explored the potential role of VMS, WR stars, Shocks, and IMBHs, in the production of \izw's high-ionization emission, and found that the IMBH scenario is able to reproduce the observed high-ionization emission in \izw. Here, we discuss these findings further and compare them with previous studies.

\subsection{Can we discount the ULX as an Ionization Source?}
\citet{Hunt2025_MIRI1} considered integrated MIRI/MRS spectra within 11 apertures, and performed a similar investigation to the one discussed in this paper, concluding that the mid-IR emission-line ratios could be explained with a low-metallicity stellar population including a substantial ULX component \citep[see also,][]{Lebouteiller2017A&A...602A..45L,Schaerer2019A&A...622L..10S}. 
Indeed, Chandra observations of \izw\ revealed the presence of a X-ray point source with $L_{X}\sim10^{39}$ erg s$^{-1}$ \citep{Bomans2002ASPC..262..141B, Thuan2004ApJ...606..213T}. 
Accretion onto an IMBH was initially proposed to power this and other ULXs, as the observed X-ray luminosity could be consistent with the Eddington luminosity of a $\sim10^3,M_{\odot}$ black hole \citep{Colbert1999,Madhusudhan2006}. However, supercritical accretion onto stellar-mass compact objects in X-ray binaries is now increasingly favored as the underlying mechanism \citep{Thuan2004ApJ...606..213T,Kaaret2004MNRAS.351L..83K,King2020}. 
In the specific case of \izw, \cite{2024ApJ...970....8Y} performed a multi-epoch spectral analysis of the X-ray spectrum and determined that its time time-evolution is consistent with a slim disk and likely a compact stellar object undergoing supercritical accretion. 

Nevertheless, our mid-IR spatially resolved analysis challenges the role of the ULX as the main ionizing source in \izw. In particular, in Figures~\ref{fig:contours} and \ref{fig:stars_gas_high}, we showed that the region where \heii, \oiv, and \nev\ peak does not match the location of the ULX, suggesting that the ULX is not physically connected to the high-ionization emission. This result is further supported by our finding that the ULX-only models of \citet{Richardson2025} (i.e., $f_{AGN}=0$) fail to reproduce the highest observed high-ionization line ratios (Figure~\ref{fig:IMBH_line_ratios}), suggesting that the ULX spectrum cannot account for the required ionizing photon budget. For these reasons, we conclude that the ULX is not a primary ionizing source of the high-ionization emission in \izw.

\subsection{Can we discount Wolf-Rayet and Very Massive Stars?}
To explore metal-poor populations and VMS, we used the SB99 models produced by \cite{Hawcroft2025} for a population of stars arising from Kroupa IMF with upper mass limit of 300$M_{\odot}$, and range of metallicities. Comparing that with our observed rates, we find that a 4.0 Myr population of metal-free stars with VMS are able to reach the observed Q(He$^{2+}$). A scenario of pristine (i.e., $Z=0.0Z_{\odot}$) was also explored in \cite{Kehrig2015ApJ...801L..28K}. Using the rotating $Z=0$ models from \cite{Yoon2012}, and comparing the theoretical values of $Q$(He$^{2+}$) to the measured values, they found that 8-10 stars with initial masses of 100$M_{\odot}$ could explain the requisite helium ionizing flux. Nevertheless, pristine stars would be expected to form within zero-metallicity gas, and although the galaxy may contain pockets of pristine gas in its extended HI envelope \citep{Lebouteiller2017A&A...602A..45L}, including metal-poor pockets within the NW star-forming complex \citep{RickardsVaught2025}, the high-ionization gas in \izw\ is metal-poor, not pristine. 

Previous studies such as \cite{oskinova22} favor massive star clusters has sources of high ionization emission, in their study they modeled and explored through the impact of hot superbubbles originating from a population of young massive clusters; concluding that superbubbles could explain the \heii\ emission. However, their models predict log$_{10}$\heiihb\ ratios with maximum values of -1.7, which is a 0.7 dex lower than the maximum value of log$_{10}$\heiihb\ shown in Figure \ref{fig:shock_line_ratios}. It remains uncertain if massive, nearly metal-free stars are driving the production of high-ionization emission in \izw.

In Section~\ref{sec:ionsource-stars}, we explored the potential contribution of WR stars to the highly-ionized gas emission by comparing the luminosity of the high-ionization emission produced by the SMC star AB7 to the observed \heii\ and \nev\ luminosities of \izw. This comparison requires a large population of WR stars whose presence has yet to be observationally confirmed, with the two emission lines implying inconsistent numbers of such stars. There have been claims of candidate, or conclusive, detections WC/WN stars in \izw\ via narrow-band photometry of \heii\ emission \citep{1998ApJ...507..199D}, as well as by broad \heii\ and \ion{C}{4} emission observed in single-slit optical \citep{Izotov1997} and UV \citep{Brown2002ApJ...579L..75B} observations. However, optical IFU observations of \izw\ by \cite{Kehrig2018} and \cite{RickardsVaught2021} have been unable to reliably confirm the WR stars identified in past studies.  

Despite this, completely ruling WR stars as the source(s) of very-high-ionization in \izw\ is 
challenging. This is largely due to the difficulty in detecting the observational signatures of WR stars in extremely low-metallicity environments. As previously mentioned, WR stars are primarily identified via the presence of broad helium and/or carbon emission. The prominence of these features is expected to decrease with decreasing metallicity \citep{Crowther2006A&A...449..711C}. In theory, low metallicity would increase the amount of high-energy ionizing flux produced by WR stars \citep[e.g.,][]{Hawcroft2025}, but in turn this 
reduces the production of broad helium emission, one of the main observational signatures to identify a population of WR stars. Another difficulty lies in a lack of understanding of the radiative properties of WR stars. The SMC WR star AB7 is a strong producer of \nev\ emission. However, WN/WO stars observed in M\,33 by \cite{Sander2026} contain spectral features indicative of WR stars that have skipped the WC phase entirely, a potential explanation for why WC stars are not frequently observed in low-metallicity environments.

Complicating confident identification of WR and VMS, or other stellar objects in \izw\ \citep[e.g,. stripped stars][]{Gotberg2019} is the technical limitation in the ability of isolating, and understanding, the stars in the NW star-forming complex. This is a task which is currently infeasible with current observatories, but future facilities such as  HWO will be pivotal in making strides in this task \citep{Martins2025HWO,Senchyna2025HWO} 

\subsection{Are We Potentially Missing Shock Excitation}
We compared shocks models from \citep{flury2024} to the high-ionization emission in \izw, and found that high-velocity shocks do overlap with the galaxies highest excitation, This result is in-line with previous studies which have explored shock contributions to high excitation emission \citep{thuan05}. Although the high-velocity shock models overlap with small fraction of the high-ionization emission, high-velocity shocks have not been observed in \izw \citep[see,][]{RickardsVaught2021, Arroyo-Polonio2024}. 
Having said this, shocks model typically model the emission the emission arising out of the shock itself, and thus we cannot rule out the combination of shocks$+$stars, or shocks$+$IMBH. Recently \cite{Daoutis2026} computed the emission line-ratios which contain contributions from both SSPs and shocks. The effect of combining the SSPs and shocks resulted in better overlap with emission line-ratios observed for a sample of metal-poor galaxies. However, despite the overlap, the models that best reproduced the data required older stellar populations which did not match the stellar populations in the galaxies. In the case of \izw\ which does contain a mix of young and old stars \citep{Hirschauer2024, Bortolini2024}, none of the \cite{Daoutis2026} shocks$+$stars models reach the highest levels of \heiihb\ observed in \izw.  

\subsection{Does I Zw 18 host an IMBH and does it produce the high-ionization emission?}
Finding an IMBH in \izw\ would be an extraordinary opportunity to study the evolutionary connection between stellar mass and accreting massive black hole formation channels, the feedback in dwarf galaxies, and how accretion around a BH evolves with mass \citep[see review by][]{Greene2020ARA&A..58..257G}. 
In addition to high-ionization emission lines, identifying AGN sometimes relies on observing broad-line emission originating from the ionized gas closest to the BH as well as luminous X-ray fluxes \citep[][]{Peterson1997}. In \izw, observational evidence to support the presence of BLR is absent. However, the major caveat is that the physics of black hole accretion in the regime of intermediate mass (i.e., $3<\log(M_{BH}/M_\odot)<6$) and, in turn, the effects on the surrounding (low-metallicity) ISM are still poorly understood \citep[see e.g.,][]{richardson2022,Richardson2025}. 

The BLR of AGNs is sensitive to the BH accretion rate, $\dot{m}$, and a theoretical analysis of the physics controlling the BLR by \cite{Baskin2018}, indicates that $\dot{m}$ is dependent on dust grain size and metallicity, with the rate of accretion decreasing with both parameters, such that for low-enough values of $\dot{m}$, the BLR can effectively disappear \citep{Baskin2018}. \izw, as well as other \nev-emitter BCDs \citep[e.g., SBS0335–052E, CGCG007-025;][]{Mingozzi2025,delValleEspinosa2026} are gas-rich and exhibit very high gas-to-dust ratios. It has been estimated that \izw\ contains dust grains at sizes less than or comparable to those present in other BCDs \citep[$< 0.0025$\micron;][]{Galliano2003}, in tandem with \izw's extremely low metallicity leading to an upper limit of $\dot{m}\sim 0.1$, where one could expect to form BLR weak enough evade direct detection in currently existing observations. It is important to not that much of this general picture has only been informed by accretion physics around SMBH \citep{Baskin2018,Richardson2025}, and sometimes the BLR emission can be seen only through certain lines of sight \citep{Ilic2015}.

Chandra observations of \izw\ have shown that \izw\ has a point-like X-ray emission, with a weak diffuse component. The X-ray flux within \izw\ is substantial $L_X < 10^{39}$ erg s$^{-1}$, but is likely connected to a stellar-mass accreting object, and thus far, no additional contribution from an IMBH has been needed to explain the shape of the X-ray spectrum \cite{2024ApJ...970....8Y}. To explain the weak X-ray emission from the tentative IMBH, it may be the case the IMBH is undergoing super-Eddington accretion \citep[e.g.,][]{Kaaret2013ApJ...770...20K,Brightman2019,2024ApJ...970....8Y} in contrast to the low rate needed to potentially explain the absence of a BLR as this mode of accretion produces softer X-ray emission \citep{Inayoshi2025}. Unfortunately, a detailed characterization on soft X-ray emission is difficult to obtain from the Chandra observations as the extended low =-luminosity component is observed at low S/N, and isn't observed in other X-ray imaging of \izw. \citep{oskinova22}. One explanation for the lack of soft or extended X-ray emission is that the X-ray emission could be beamed, which has been suggested based on the alignment of the three \heii\ regions with the point-like X-ray source \citep{RickardsVaught2021}.

Several questions still remain regarding the accretion and feedback of IMBHs in the extreme low-metallicity environment of these BCDs. While we cannot decisively say there \textit{is} an IMBH in \izw, there is growing evidence that IMBHs are needed to reproduce \nev\ emission in BCDs, as also concluded by other recent works based on JWST MIRI/MRS observations \citep{Mingozzi2025,delValleEspinosa2026,Daoutis2026}. 

\section{Conclusions}
We presented JWST/MIRI-MRS and Keck/KCWI observations of the extremely metal-poor galaxy \izw, combining mid-IR and optical emission-line spatially resolved diagnostics to investigate its ionized gas and the origin of its high-ionization emission. Our main findings are summarized below:

\begin{itemize}
    \item In Figure \ref{fig:line_maps}, we identified a collection of clumps showing a \neii-excess located in both the NW and SE star-forming complexes. In Section \ref{sec:ionsource-stars}, we compared the location of the clumps YSC's identified by its bright mid-IR continuum excess in \cite{Hunt2025_MIRI1}, as well as catalog of YSO's, young, old stars, identified in MIRI photometry by \cite{Hirschauer2024} and \cite{Bortolini2024}. For the SE complex, the \neii\ clump is co-spatial with a YSC identified in \cite{Hunt2025_MIRI1}. The remaining clumps do not exhibit mid-IR continuum excess, and are not co-spatial with either of the stellar objects from \cite{Hirschauer2024} and \cite{Bortolini2024}. One alternative is that the \neii\ is could be associated with a diffuse ionized gas component \citep{Dimaratos2015,Polles2019,Tarantino2024}; however, the compactness of the \neii\ emission points towards the need for an alternative explanation.

    \item In Figure \ref{fig:maps_of_ip}, we presented maps of \oiiioii, \sivsiii, and \neiiineii, which probe different ionization potentials and thus provide complementary views of the ionization structure of \izw. The optical \oiiioii\ line ratio, a notable ionization parameter tracer, was shown to be elevated at distances beyond 500~pc of the NW star-forming region, with peaks and filamentary structure. The mid-IR \sivsiii\ and \neiiineii\ maps trace the ionization structure in the immediate vicinity of the star-forming regions due to the smaller field-of-view relative to KCWI. While \sivsiii\ shows a spatial structure similar to \oiiioii, suggesting that it is a useful mid-IR tracer of the ionization parameter, \neiiineii\ shows pockets where the ratio decreases by $\sim 0.5$ dex, with no corresponding decrease in \oiiioii. These localized \neiiineii\ decreases are due to the enhanced \neii\ clumps, indicating that the \neiiineii\ may be tracing either different ionizing sources, or diffuse gas, not imprinted on the \oiiioii\ or \sivsiii\ ratios.
    
    \item We presented in Figure\ref{fig:maps_of_ionizing_flux} maps of the ionizing photon rates for hydrogen, $Q$(H$^{+}$), and doubly-ionized helium, $Q$(He$^{2+}$) derived frp, the optical recombination lines of \hb\ and \heii. Discussed in Section \ref{sec:sources}, we compared the $Q$(He$^{2+}$), integrated over the \nev\ spaxels, to those predicted from updated SB99 models which have been tailored to the metallicity of \izw\ \citep{Hawcroft2025} to test whether these models could explain the high-ionization \heii emission. We found that the SB99 models under-predict the value of $Q$(He$^{2+}$) by an order of magnitude. Furthermore, we performed a similar comparison with the SB99 metal-free VMS models. While these models reach the requisite $Q$(He$^{2+}$), they over-predict $Q$(H$^{+}$), abd currently there is no evidence of metal-free gas in the NW star-forming complex to support such a population of metal-free VMS. 
    
    \item  In Section \ref{sec:ionsource-stars}, we explored if metal-poort WR stars could produce the high-ionization emission. We compared the luminosity of \nev\ emission originating from the SMC WR stars AB7 to that of \izw, and found that at $\sim$ 130 AB7-like WR stars would be needed to produce the galaxy's \nev\ emission. However, comparing the \heii\ luminosity of the \nev\ emitting region to AB7's \nev\ luminosity, only 19 AB7-like WR stars could be present. This contradiction suggests that while WR stars could be producing \nev\, they are not responsible for the majority of the \nev\ emission. 

    \item We investigated in Section \ref{sec:shock_excitation} if shocks could reproduce the high-ionization emission in \izw. We found that the shock models exhibited only a minor overlap with the highest intensity emission, but generally do not reproduce the majority of the observed emission high-ionization emission line ratios. While we cannot rule out that shocks contribute to the emission line spectrum, our findings indicate shocks are not the primary contributor to the highly ionized gas

    \item We thoroughly explored several sources as the principle driver of \izw's high-ionization emission. Of the sources, and described in Section \ref{sec:sources}, we found that \cite{Richardson2025} models of emission-line ratios arising from a stellar population of age 1 Myr to 25 Myr with a few percent contribution from a 10$^{5}M_{\odot}$ IMBH \textit{best} reproduce the He II, \oiv, and \nev, emission in \izw. We use the \heiihb\ line ratio to approximately map the influence of the IMBH across the galaxy. As shown in Figure \ref{fig:agn_mask}, the spaxels with the highest \heiihb, \oiv/\hhuma, and \nev/\hhuma\ ratios require models with significant contribution from an AGN ($f_{agn}>$ 32\%). 
\end{itemize}

\section{Acknowledgments}

This work is based on observations made with the NASA/ESA/CSA James Webb Space Telescope. The data were obtained from
the Mikulski Archive for Space Telescopes at the Space Telescope Science
Institute, which is operated by the Association of Universities for Research in Astronomy, Inc., under NASA contract NAS503127 for JWST. The JWST MIRI observations are associated with program JWST-3533. RV is grateful for the support of this
program, provided by NASA through a grant from the Space Telescope Science Institute.
The specific observations analyzed can be accessed via~\dataset[10.17909/n80x-b534]{http://dx.doi.org/10.17909/n80x-b534}.
MM and BLJ are thankful for support from the European Space Agency (ESA).
CR acknowledges support from NASA grant 74680NSSC26K0029.
Some of the data presented herein were obtained at Keck Observatory, which is a private 501(c)3 non-profit organization operated as a scientific partnership among the California Institute of Technology, the University of California, and the National Aeronautics and Space Administration. The Observatory was made possible by the generous financial support of the W. M. Keck Foundation. The raw Keck Observatory date presented herein, once public, can be accessed from the Keck Observatory Archive (KOA), which is operated by the W. M. Keck Observatory and the NASA Exoplanet Science Institute (NExScI), under contract with the National Aeronautics and Space Administration. The authors wish to recognize and acknowledge the very significant cultural role and reverence that the summit of Maunakea has always had within the Native Hawaiian community. We are most fortunate to have the opportunity to conduct observations from this mountain.

\bibliography{izw18}
\bibliographystyle{aasjournal}
\end{document}